\RequirePackage{fix-cm}
\documentclass{article}

\usepackage{float}
\floatstyle{ruled}
\newfloat{algorithm}{tbp}{loa}
\floatname{algorithm}{Algorithm}

\usepackage[preprint]{corl_2026}

\makeatletter
\if@preprinttype
  \hypersetup{
    pdftitle={Beyond Raw Simulation FPS: Durable Multi-Solver Physics-State Production on Multi-GPU Nodes},
    pdfauthor={Sida He},
    pdfsubject={Preprint}
  }
\else\if@conferencefinal
  \hypersetup{
    pdftitle={Beyond Raw Simulation FPS: Durable Multi-Solver Physics-State Production on Multi-GPU Nodes},
    pdfauthor={Sida He},
    pdfsubject={Proceedings of the 10th Conference on Robot Learning (CoRL 2026)}
  }
\else
  \hypersetup{
    pdftitle={Beyond Raw Simulation FPS: Durable Multi-Solver Physics-State Production on Multi-GPU Nodes},
    pdfauthor={Anonymous Submission},
    pdfsubject={Submitted to CoRL 2026}
  }
\fi\fi
\makeatother

\usepackage[utf8]{inputenc}
\usepackage[T1]{fontenc}

\usepackage{microtype}
\usepackage{amsmath,amssymb}
\usepackage{booktabs}
\usepackage{tabularx}
\usepackage{pdflscape}
\usepackage{multirow}
\usepackage{graphicx}
\usepackage{enumitem}

\setlist[itemize]{leftmargin=1.4em, itemsep=1.6pt, topsep=2.5pt, parsep=0pt}
\setlist[enumerate]{leftmargin=1.5em, itemsep=1.6pt, topsep=2.5pt, parsep=0pt}
\title{Beyond Raw Simulation FPS: Durable Multi-Solver Physics-State Production on Multi-GPU Nodes}

\author{
  Sida He\\
  Huawei Inc., China\\
  \texttt{hesida1@huawei.com}
}

\begin{document}
\maketitle

%===============================================================================
\begin{abstract}
How fast can GPU simulators generate training data for robot policies and physical world models?
We measure seconds of validated trajectories committed to disk per GPU-hour.
Across rigid, soft-body, and cloth workloads on eight NVIDIA A800 GPUs, we find that tuned cloth simulation outpaces storage and that cloning parallel environments masks this bottleneck. Randomizing initial poses reduces lossless compression ratios from $7.07\times$ to $1.13\times$ on cloth and from $14.75\times$ to $1.07\times$ on a small Incremental Potential Contact (IPC) scene.
Switching solvers costs $15$--$30$\,s per scene rebuild, making frequent work stealing expensive.
We present \textbf{HetOpt}, which combines per-solver data contracts and standalone verification with targeted solver optimizations, asynchronous persistence, and affinity-aware scheduling.
In 100-step cloth runs, HetOpt achieves $1.79\times$ the durable throughput of a tuned native baseline ($2.97\times$ the default).
Over 60\,s, asynchronous persistence sustains $2.00\times$ the throughput of synchronous writes on cloth and $1.324\times$ on rigid bodies.
When demand shifts in a 180\,s mixed workload, HetOpt improves durable throughput by $19.0\%$ and the quota cycle rate by $10.5\%$ over static proportional allocation.
\end{abstract}


%===============================================================================
\section{Introduction}
\label{sec:intro}

GPU physics simulators advance thousands of environments in parallel~\citep{makoviychuk2021isaacgym,freeman2021brax,zakka2025mujoco,genesis2024}. Alongside real-world demonstrations from Open X-Embodiment~\citep{oneill2024oxe} and DROID~\citep{khazatsky2024droid}, simulated trajectories supply training data for robot policies and world models across rigid and deformable objects~\citep{bear2021physion,mandlekar2023mimicgen,genesis2024,mittal2025isaaclab}.

A trajectory pipeline must extract states from GPU memory, validate them, optionally compress them, and commit them to disk with \texttt{fsync} and atomic index updates. These steps can dominate runtime.
In a 100-step cloth benchmark on eight NVIDIA A800 GPUs, an optimized solver steps at $25{,}076$ environment steps per second (\texttt{env-steps/s}), yet writing each step synchronously to disk reduces output to $9{,}555$\,\texttt{env-steps/s}---only $38.1\%$ of stepping speed.
Overlapping simulation with asynchronous transfer, compression, and disk commits raises output to $16{,}164$\,\texttt{env-steps/s}, using $89\%$ of the measured storage bandwidth.

We therefore measure how much simulated time a node commits to disk as \emph{validated physics-state and contact trajectories} per GPU-hour (\texttt{sim-s/GPU-hr}).
We study three questions in Genesis~\citep{genesis2024} using articulated rigid bodies, the Semi-Analytic Primal finite-element method (SAP-FEM)~\citep{castro2023sap}, Incremental Potential Contact FEM (IPC-FEM via \texttt{libuipc})~\citep{li2020ipc,libuipc2024}, and Position-Based Dynamics (PBD)~\citep{macklin2016xpbd}.

\begin{enumerate}
  \item \textbf{How much does solver acceleration improve durable output?}
  On eight GPUs, kernel fusion speeds up cloth simulation by $23.5\%$, yet with synchronous writes the output rate rises by only $6.0\%$.

  \item \textbf{Which bottlenecks and correctness risks depend on the solver?}
  Partial resets slow the rigid fast path. SAP launches iterative kernels from the host, particle reordering dominates PBD's default grid, and IPC coupling clears exported nodal velocities.

  \item \textbf{How can a multi-GPU node sustain balanced output across heterogeneous solvers?}
  Batch job durations span $4.1\times$ across solver families, yet a single switch costs $15$--$30$\,s to rebuild a scene. Our greedy work-stealing baseline spends hundreds of GPU-seconds on these switches. We study when to retain a warm scene and when to reassign a GPU to a family that is behind on its quota.
\end{enumerate}

Our system, \textbf{HetOpt}, addresses these questions through four contributions.
\begin{itemize}
  \item \textbf{Metrics and Diagnosis (Section~\ref{sec:char}).} We define durable valid goodput and establish baselines with hash-only PBD tuning, calibrated SAP contact capacity, and corrected IPC velocity export.
  \item \textbf{Explicit Data Contracts and Targeted Solver Fixes (Sections~\ref{sec:design_schema}--\ref{sec:design_solver}).} Self-describing shards identify the channels each solver supports. A standalone reader decodes them without the simulator. We restore accurate IPC velocities over a device-resident GPU bridge and add fused, runtime-guarded PBD kernels.
  \item \textbf{Asynchronous Persistence Pipeline (Section~\ref{sec:design_l4}).} Guided by a stage-level capacity model, \emph{Decoupled-L4} overlaps device-to-device (D2D) and device-to-host (D2H) staging rings, Global Interpreter Lock (GIL)-free parallel Zstd and 32-bit cyclic redundancy check (CRC32) threads, and atomic single-writer commits with bounded backpressure and crash recovery.
  \item \textbf{Affinity-Aware Scheduling (Sections~\ref{sec:design_sched}--\ref{sec:eval}).} We introduce a quota cycle metric and an anti-thrashing dispatcher (Algorithm~\ref{alg:antithrash}). Experiments on 1--8 A800 GPUs measure solver and storage costs, scheduling under steady and drifting demand, and codec fidelity.
\end{itemize}

\section{Metrics, Workloads, and Key Empirical Findings}
\label{sec:char}

\subsection{Measuring Durable Data Production}
\label{sec:char_metrics}

A GPU worker runs a \textbf{batch job} of $N_j$ parallel \textbf{episodes}. Each episode advances $L_j$ \textbf{environment steps} of duration $\Delta t_j$, so job $j$ contributes $N_j L_j\Delta t_j$ \textbf{simulation seconds}. For mixed workloads we also count completed \textbf{quota cycles} per second (Section~\ref{sec:design_sched}).
Throughout, we distinguish binary \texttt{MiB/s} ($1024^2$\,B/s) from decimal \texttt{MB/s} ($1000^2$\,B/s).

\paragraph{Raw Stepping Speed vs.\ Durable Valid Goodput.}
We denote raw in-memory stepping speed by $G_1$ and durable production by $G_2$, with corresponding step rates $R_1$ and $R_2$ in \texttt{env-steps/s} (Eq.~\eqref{eq:capacity_model}). We define \emph{durable valid goodput} as
\begin{equation}
  G_2 \;=\; \frac{\sum_{j \in \mathcal{V}} N_j\, L_j\, \Delta t_j}{\frac{1}{3600} \int_{0}^{T_{\mathrm{end}}} N_{\mathrm{GPU}}(t)\,\mathrm{d}t} \quad \text{[\texttt{sim-s/GPU-hr}]},
  \label{eq:g2}
\end{equation}
where $\mathcal{V}$ contains valid, durably committed jobs, deduplicated by ID across retries. The integral counts GPU time, including failed jobs, using the active GPU count $N_{\mathrm{GPU}}(t)$. The timer runs through final pipeline drainage, checksums, and \texttt{fsync}. We time standalone audits separately (Section~\ref{sec:eval_proto}).

\subsection{Workloads and Hardware Platform}
\label{sec:char_workloads}

All experiments run on an 8$\times$ NVIDIA A800-SXM4-80GB node (CUDA 12.4, dual-socket non-uniform memory access [NUMA] Intel Xeon Platinum 8378A with 64 physical cores / 128 threads, 1.0\,TiB RAM) writing to a shared local NVMe/scratch volume.
To establish the node's durable storage ceiling prior to simulation, we benchmarked $1, 2, 4,$ and $8$ concurrent atomic-shard writers: sustained write bandwidth scales as $683.9$, $932.8$, $1{,}241.5$, and $\mathbf{1{,}508.1 \pm 21.0}$\,\textbf{MiB/s} ($1{,}581.4$\,MB/s; \texttt{fsync} p50 latency $125.6$\,ms at $8$ writers).

\begin{figure}[t]
  \centering
  \includegraphics[width=\textwidth]{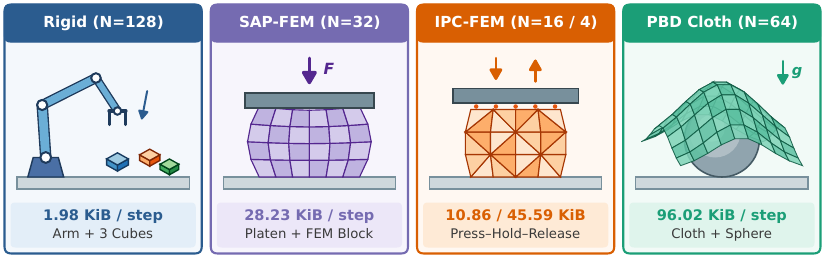}
  \caption{\textbf{Four simulated physics families and their per-step state payloads.} Under the \emph{Solver-Supported Dynamics Schema}, per-environment raw state sizes span $48\times$, from articulated rigid manipulation ($1.98$\,KiB/step) to dense cloth meshes ($96.02$\,KiB/step).}
  \label{fig:workloads}
\end{figure}

Figure~\ref{fig:workloads} illustrates our four simulated physics families and Table~\ref{tab:workloads} summarizes all five controlled headless workloads, spanning fast articulated manipulation, compliant FEM compression, intersection-free IPC contact, dense cloth/rope PBD, and mixed 8-GPU fleet production.
Raw per-step state payloads span $48\times$---from $1.98$\,KiB for rigid manipulation to $96.02$\,KiB for dense cloth---explaining why deformable workloads saturate storage long before rigid or FEM workloads.

\begin{table}[t]
\centering
\caption{Five controlled physics-state generation workloads on the 8$\times$ A800 node (all $\Delta t = 0.02$\,s). Per-environment and full-frame sizes follow the \emph{Solver-Supported Dynamics Schema} (Section~\ref{sec:design_schema}); Rigid frame size is for $N{=}128$ and PBD sizes are for \texttt{B3-medium} ($N{=}64$).}
\label{tab:workloads}
\footnotesize
\setlength{\tabcolsep}{2.8pt}
\begin{tabularx}{\textwidth}{l l c r r >{\raggedright\arraybackslash}X}
\toprule
\textbf{Workload} & \textbf{Solver} & \textbf{$N$} & \textbf{Bytes/Step} & \textbf{Frame} & \textbf{Physical Task \& Stress Profile} \\
\midrule
\texttt{B0} / \texttt{ContBatch} & Rigid & 128/64 & 1.98\,KiB & 254\,KiB\,(128) & Franka arm + 3 randomized cubes; fast stepping, plus $20/120$-step resets. \\
\texttt{B2-SAP} & SAP-FEM & 32 & 28.23\,KiB & 903\,KiB & Platen compressing compliant FEM block; compute-heavy. \\
\texttt{B2-IPC} (sm/md) & IPC-FEM & 16 / 4 & 10.86 / 45.59\,KiB & 174/182\,KiB & Press--hold--release on tet FEM (\texttt{libuipc}); Newton-barrier variance. \\
\texttt{B3} (sm/md/lg/rp) & PBD & 32--128 & 96.02\,KiB\,(md) & 6.0\,MiB\,(md) & Cloth over sphere (901--16,387 pts) \& rope; extreme 8-GPU I/O load. \\
\texttt{B4} (Mixed Fleet) & All 4 & 16--128 & Mixed & Mixed & 8-GPU quota fleet mixing all four families ($4.1\times$ job-time spread). \\
\bottomrule
\end{tabularx}
\end{table}

\subsection{Four Empirical Findings from Workload Profiling}
\label{sec:char_findings}

\paragraph{1. Frequent Partial Resets Invert the Rigid Fast Path.}
In Genesis, \texttt{performance\_mode=True} accelerates steady zero-reset rigid rollouts (\texttt{B0}, $N{=}128$) by $+48.1\%$ ($57.5\text{k} \to 85.1\text{k}$\,env-steps/s).
Across partial-reset horizons $L \in \{20, 50, 100, 200, 500\}$, this fast path drops to $0.212\times$, $0.249\times$, $0.325\times$, $0.452\times$, and $0.738\times$ of \texttt{performance\_mode=False}---up to a $4.71\times$ slowdown---and degrades mixed-horizon continuous batching by $-45\%$.
We use reset frequency to select the execution path.

\paragraph{2. SAP Dynamic Loops Lower to the Host CPU on A800.}
On A800 (\texttt{sm\_80}), the compiler lowers SAP's dynamic Newton and preconditioned conjugate gradient (PCG) \texttt{do\_while} loops into C++ host loops issuing per-iteration kernel launches with zero \texttt{cuGraphLaunch} calls.
Attempting to amortize this via Python-level graph batching or serial active-set compaction introduces synchronous device-to-host readbacks, inflating 20-step wall time from $1.52$\,s to $1.74$--$2.70$\,s (Appendix~\ref{app:pbd}).
We retain the native SAP path and calibrate its contact buffers.

\paragraph{3. PBD Hash Resolution and Physical Boundaries.}
With the default $150^3$ hash grid, the particle reordering kernel accounted for $57.5\%$--$96.6\%$ of GPU kernel time across the profiled PBD configurations. This kernel clears grid entries, computes prefix sums, and reorders particles.
Changing the physical domain along with the grid altered boundary collisions, producing $312.1$\,mm RMS position drift on \texttt{B3-small} at step 100.
\textbf{Hash-Only Spatial Grid Tuning} preserves the domain and adjusts only resolution and cell size. Drift fell to $2.2$\,mm, with no missed neighbor pairs or hash wrap aliases in 300-step multi-seed audits (Appendix~\ref{app:pbd}). We use this \emph{Native-Tuned} baseline throughout.

\begin{figure}[t]
  \centering
  \includegraphics[width=\textwidth]{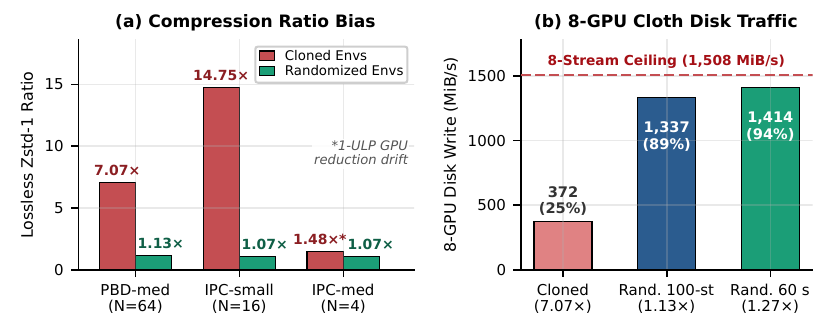}
  \caption{\textbf{Cloned parallel environments inflate compression ratios and conceal the storage wall.} (a)~Lossless Zstd-1 ratios drop sharply once parallel environments start from randomized poses ($7.07\times \to 1.13\times$ on cloth; $14.75\times \to 1.07\times$ on small IPC; on denser \texttt{IPC-medium}, 1-ULP GPU reduction drift breaks bit identity even when cloned). (b)~8-GPU cloth disk write rates across cloned 100-step, randomized 100-step, and randomized 60\,s sustained runs: cloning keeps traffic at $372$\,MiB/s ($25\%$ of ceiling), whereas randomized production reaches $1{,}337$--$1{,}414$\,MiB/s ($89$--$94\%$ of the $1{,}508$\,MiB/s ceiling).}
  \label{fig:clone_bias}
\end{figure}

\paragraph{4. Cloned Parallel Environments Mask the Storage Wall.}
When parallel environments share identical initial conditions, lossless compressors exploit cross-environment duplication rather than physical trajectory smoothness (Figure~\ref{fig:clone_bias}).
On 8-GPU cloth (\texttt{B3-medium}, $N{=}64$), cloned environments achieve a $7.07\times$ Zstd-1 ratio ($372$\,MiB/s, $25\%$ of the disk ceiling), making I/O appear negligible.
Once environments start from randomized poses, the float32 compression ratio falls to $\mathbf{1.13\times}$, pushing 8-GPU traffic to $1{,}337$--$1{,}414$\,MiB/s against the $1{,}508$\,MiB/s disk ceiling.
The same artifact arises in \texttt{B2-IPC} (Figure~\ref{fig:clone_bias}a; Appendix~\ref{app:sustained}, Figure~\ref{fig:forensics}a): cloned \texttt{B2-small} ($N{=}16$) stays $100.0\%$ bit-identical in position ($14.75\times$), while denser \texttt{B2-medium} ($N{=}4$, $1{,}941$ vertices) drifts by 1 unit in the last place (ULP) across GPU reductions ($1.48\times$), and randomized runs yield a compression ratio close to that of a single environment ($1.07\times$).
We therefore randomize each environment independently in the production benchmarks.

\section{HetOpt System Design}
\label{sec:design}

\begin{figure}[t]
  \centering
  \includegraphics[width=0.90\textwidth]{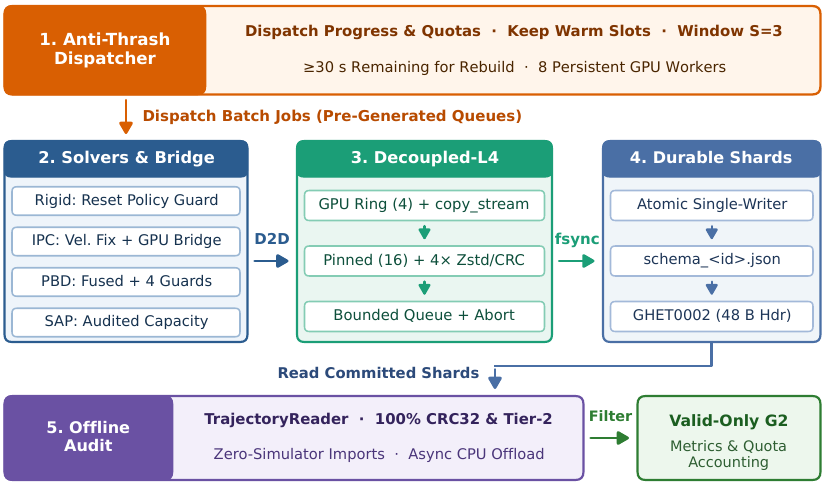}
  \caption{\textbf{Five stages of trajectory production.} (1)~The dispatcher assigns jobs to eight NUMA-pinned workers. (2)~Solvers and the coupling bridge export physical states. (3)~Decoupled-L4 stages transfers and compresses frames. The illustrated \texttt{B3-medium} worker uses 16 pinned host slots and four codec threads. (4)~A writer commits shards atomically with \texttt{fsync}. (5)~A standalone reader verifies committed shards. Only valid jobs count toward $G_2$ and quota progress.}
  \label{fig:arch}
\end{figure}

\textbf{HetOpt} coordinates four layers of the production stack across five runtime stages (Figure~\ref{fig:arch}). The data contract specifies what to record, the solver supplies the states, the persistence pipeline commits them, and the dispatcher allocates GPUs across solver families.

\subsection{Explicit Data Contracts and Standalone Verification}
\label{sec:design_schema}

A common pitfall in multi-solver logging is forcing every solver into a single rigid schema and zero-filling unsupported fields---such as contact impulses in PBD---causing downstream learners to conflate missing instrumentation with zero physical contact.
HetOpt instead separates \emph{State-Only} logging (kinematics and static context) from the \textbf{Solver-Supported Dynamics Schema}, where each solver records only the physical channels it genuinely computes.
Rigid (\texttt{B0}, 11 channels), SAP (\texttt{B2-SAP}, 8 channels), and IPC (\texttt{B2-IPC}, 7 channels) export control actions alongside solver-derived contact signals, whereas cloth PBD (\texttt{B3-PBD}, 2 channels, $6{,}292{,}992$\,B/step at $N{=}64$) explicitly marks \texttt{contact\_impulse} as \texttt{unsupported} in metadata and omits it from binary payloads (Appendix~\ref{app:schema}).

\begin{samepage}
Each dataset has an atomically committed descriptor (\texttt{schema\_<id>.json}). Each $48$\,B frame header stores the schema hash, episode ID, step index, payload length, CRC32, simulation time, and reset generation. The standalone \texttt{TrajectoryReader} uses these fields to decode shards without Genesis or PyTorch.
\end{samepage}

HetOpt checks data quality at three stages (Section~\ref{sec:eval_proto}).
\begin{itemize}
  \item \textbf{Tier 1 (online).} Workers monitor nonfinite values, solver errors, divergence, velocity export, and contact capacity. In dedicated runs, they accumulate capacity checks on the GPU at each control step without a host barrier.
  \item \textbf{Tier 2 (offline).} The \texttt{TrajectoryReader} verifies every frame's CRC32 checksum. On sampled frames it checks penetration ($\le 0.02$\,m), monotonic timestamps, and IPC backward-Euler velocity agreement ($<10^{-3}$\,m/s).
  \item \textbf{Tier 3 (regression).} Solver outputs are compared with frozen numerical references.
\end{itemize}
Failed jobs contribute only to GPU time in Eq.~\eqref{eq:g2}. Job IDs prevent double counting across retries.

\subsection{Targeted Solver and Coupling Optimizations}
\label{sec:design_solver}

\paragraph{Rigid Reset Policy Guard.}
Because \texttt{performance\_mode=True} accelerates steady rollouts but regresses up to $4.71\times$ under frequent partial resets (Section~\ref{sec:char_findings}), HetOpt activates it only when reset frequency is $<10^{-3}$/step and horizon $L \ge 1{,}000$.
For continuous-batching workloads, HetOpt selects \texttt{performance\_mode=False} with asynchronous slot replenishment and lean headless resets that skip non-physical bookkeeping while resetting solver warm-starts, friction history, and random state ($<10^{-5}$\,m single-episode parity).

\paragraph{SAP Capacity Calibration.}
For SAP on \texttt{sm\_80}, we retain the native execution path and match upstream vertex positions exactly. We allocate $1{,}024$ contact slots and $2{,}048$ collision pairs for \texttt{B2-small} production. This compute-bound workload tests how much compression helps when the disk has spare capacity.

\begin{samepage}
\paragraph{Device-Resident IPC Bridge and Velocity Restoration.}
In upstream Genesis, two-way \texttt{libuipc} coupling clears exported FEM nodal velocities after each step (leaving a $7.42\times 10^{-2}$\,m/s finite-difference error) and shuttles state through host NumPy arrays.
We first construct a \emph{Native-Corrected} baseline that restores backward-Euler velocities along the upstream host path (cutting velocity error to $6.89\times 10^{-7}$\,m/s at a $1.4\%$--$3.2\%$ stepping cost).
We then introduce a \textbf{Device-Resident IPC Bridge} that exchanges FEM and rigid state directly via GPU \texttt{BufferView} pointers and performs precision/layout conversions on device, matching \emph{Native-Corrected} to $1.86\times 10^{-9}$\,m under independent per-episode resets (\texttt{recover(0)+retrieve()}, $1.56$--$1.97$\,ms/episode).
\end{samepage}

\paragraph{Fused PBD Kernels with Automatic Safety Fallbacks.}
After hash-grid tuning, stretch and bending accounted for $28.8\%$--$30.8\%$ of GPU kernel time across the three cloth scenes, particle collisions for $23.0\%$--$26.5\%$, and hash reordering and sorting for $24.6\%$--$31.6\%$. On rope, the corresponding shares were $21.4\%$, $11.1\%$, and $34.7\%$.
Genesis's native stretch solver parallelizes over edges using global \texttt{atomicAdd} into a shared \texttt{dpos} buffer, followed by a second kernel to apply and zero \texttt{dpos}.
HetOpt adds three independently toggleable kernels:
(1)~\textbf{GatherStretch} flips parallelization from edges to vertices via a static compressed sparse row (CSR) adjacency table and ping-pong position buffers;
(2)~\textbf{SkipFluid} bypasses empty fluid-density kernels when no fluid particles are present; and
(3)~\textbf{CollRegAcc} accumulates collision displacements in thread registers before a single writeback.

At Jacobi iteration $t \in \{0, \dots, K_{\mathrm{it}}-1\}$, \emph{GatherStretch} updates each free cloth or rope vertex $i$ by gathering over its incident edges $j \in \mathcal{N}(i)$:
\begin{equation}
  x_i^{(t+1)} \;=\; x_i^{(t)} \;+\; w_i \sum_{j \in \mathcal{N}(i)} \omega_{ij}\,
  \frac{-\bigl(\|x_i^{(t)} - x_j^{(t)}\|_2 - \ell_{ij}\bigr)}{w_i + w_j + \alpha_{ij}/\Delta t_{\mathrm{sub}}^2}\,
  \frac{x_i^{(t)} - x_j^{(t)}}{\|x_i^{(t)} - x_j^{(t)}\|_\varepsilon},
  \label{eq:jacobi_gather}
\end{equation}
where $w_i = 1/m_i$, $w_j = I_{\text{free}}(j)/m_j$ with indicator $I_{\text{free}}(j) \in \{0,1\}$, $\ell_{ij}$ is rest length, $\alpha_{ij}$ is compliance, $\omega_{ij}$ is per-edge relaxation weight, $\Delta t_{\mathrm{sub}}$ is substep duration, and $\|v\|_\varepsilon = \sqrt{\|v\|_2^2 + \varepsilon}$ is Genesis's regularized Euclidean norm.
\emph{GatherStretch} computes the same Jacobi update with a different FP32 summation order. In state-reset microbenchmarks, the maximum position difference was $2.98\times 10^{-8}$\,m. Gathering removes atomic contention and global \texttt{dpos} traffic and halves the kernel launches (Table~\ref{tab:gather_vs_scatter}).
\emph{GatherStretch} requires static topology, fixed material parameters, \texttt{fp32}, and even $K_{\mathrm{it}}$ so the final write lands in \texttt{particles.pos}. Otherwise HetOpt warns and uses the native kernel. \emph{SkipFluid} requires zero fluid particles. Scene policy controls \emph{CollRegAcc}.

\begin{table}[t]
\centering
\caption{Genesis's native constraint-centric stretch solver vs.\ HetOpt's vertex-centric \emph{GatherStretch} (Eq.~\eqref{eq:jacobi_gather}).}
\label{tab:gather_vs_scatter}
\footnotesize
\renewcommand{\arraystretch}{0.94}
\setlength{\tabcolsep}{4.0pt}
\begin{tabularx}{\textwidth}{l >{\raggedright\arraybackslash}X >{\raggedright\arraybackslash}X}
\toprule
\textbf{Property} & \textbf{Native Constraint-Centric Scatter} & \textbf{HetOpt Vertex-Centric \emph{GatherStretch}} \\
\midrule
Parallelization unit & Per-edge constraint $(i,j)$ & Per-vertex $i$ via static CSR $\mathcal{N}(i)$ \\
Write synchronization & Global \texttt{atomicAdd} into shared \texttt{dpos} & Exclusive thread write to ping-pong \texttt{pos\_tmp}/\texttt{pos} \\
Intermediate buffers & Global \texttt{dpos} read/write + per-iter zeroing & Register accumulator \texttt{dpos\_acc} + ping-pong buffer \\
Launches ($K_{\mathrm{it}}$ iters) & $2K_{\mathrm{it}}$ (scatter + apply/zero) & $K_{\mathrm{it}}$ (fused gather + update; requires even $K_{\mathrm{it}}$) \\
Numerical parity & Reference Genesis Jacobi update & State-reset difference ($\le 2.98\times 10^{-8}$\,m) \\
\bottomrule
\end{tabularx}
\end{table}

\subsection{Asynchronous Persistence Pipeline (\texorpdfstring{\emph{Decoupled-L4}}{Decoupled-L4})}
\label{sec:design_l4}

\paragraph{Stage Capacity Model.}
Let $R_1$ and $R_2$ be aggregate raw and durable rates in \texttt{env-steps/s}, $b$ the payload in \texttt{MiB/env-step}, and $r$ the ratio of raw to compressed bytes. The node's PCIe transfer, codec input, and storage bandwidths (in \texttt{MiB/s}) bound the pipeline rate.
\begin{equation}
  R_2 \;\lesssim\; \min\!\left(R_1,\;\; \frac{B_{\mathrm{D2H}}}{b},\;\; \frac{B_{\mathrm{codec}}}{b},\;\; \frac{r\,B_{\mathrm{storage}}}{b}\right),
  \qquad
  G_2 \;=\; \frac{3600\,\Delta t}{N_{\mathrm{GPU}}}\,R_2,
  \label{eq:capacity_model}
\end{equation}
The $G_2$ conversion assumes a fixed GPU count and uniform $\Delta t$. Stream contention and periodic \texttt{fsync} calls can reduce the achieved rate.

\begin{samepage}
We estimate the compute-to-storage crossover for \texttt{B3-medium} using $b=98{,}328$\,B/env-step ($0.0938$\,MiB/env-step) and $B_{\mathrm{storage}}=1{,}508.1$\,MiB/s.
\begin{itemize}
  \item On 1--4 GPUs, the 100-step runs are \textbf{compute-bound}. At $r=1.134$, the storage limit is $18.2\text{k}$\,env-steps/s, above the raw $3.17\text{k}$--$12.6\text{k}$\,env-steps/s.
  \item On eight GPUs, raw stepping reaches $25.1\text{k}$\,env-steps/s. The pipeline becomes \textbf{storage-bound} and commits $16.2\text{k}$\,env-steps/s at $1{,}336.5$\,MiB/s.
  \item Over 60\,s, periodic resets and full trajectories yield $r=1.27$ with Zstd-1. The estimated limit rises to $20.5\text{k}$\,env-steps/s. We measure $19.2\text{k}$ at $1{,}414.5$\,MiB/s.
  \item At $r=2.00$ with opt-in fixed-point coding, storage can sustain over $32\text{k}$\,env-steps/s, exceeding raw stepping speed (Section~\ref{sec:eval_codecs}).
\end{itemize}
\end{samepage}

\paragraph{Overlapping Transfers, Compression, and Writes.}
A single-threaded writer stalled 84 times with raw data and 85 times with Zstd in 100-step cloth traces ($600.5$\,MiB each). Frame times rose from $17.0$ to $24.3$\,ms and from $16.9$ to $25.6$\,ms, respectively. Pageable \texttt{.cpu()} copies reached $590$--$735$\,MiB/s on the default stream. Across 100 frames, transfer, packing, compression, CRC32/write, and \texttt{fsync} ran serially for $1{,}017$, $71$, $556$, $825$, and $39$\,ms, respectively.

Each \texttt{B3-medium} worker in \textbf{Decoupled-L4} overlaps three stages.
\begin{enumerate}
  \item \textbf{Transfer.} A dedicated \texttt{copy\_stream} moves tensors from a four-slot GPU ring to a 16-slot pinned host ring without \texttt{torch.cat}. Each GPU slot becomes reusable as soon as its D2H transfer completes.
  \item \textbf{Compression.} Four threads per GPU process zero-copy \texttt{memoryview} slices using Zstd-1 and \texttt{zlib.crc32} with the GIL released. Compression frees the pinned slots. The 60\,s rigid benchmark uses two threads per GPU.
  \item \textbf{Commit.} A single writer preserves frame order. It calls \texttt{fsync} on the data, writes and syncs a temporary index, installs it with \texttt{os.replace}, and syncs the directory.
\end{enumerate}
Bounded queues propagate explicit backpressure when storage saturates. On any stage error (\texttt{ENOSPC} or thread exception), an atomic \texttt{\_abort\_event} wakes all waiters for deadlock-free exit, and uncommitted shard tails are quarantined on restart.

\subsection{Multi-GPU Scheduling Without Thrashing}
\label{sec:design_sched}

In \texttt{B4}, a 100-step calibration job takes $1.58$\,s for rigid bodies, $1.84$\,s for IPC, $2.00$\,s for PBD, and $6.45$\,s for SAP. Switching solver families costs $15$--$30$\,s, more than twice the longest of these jobs. The greedy baseline spends $668$--$683$\,GPU-s per run rebuilding scenes.

\paragraph{Balanced Fleet Progress (Quota Cycle Rate).}
A heterogeneous scheduler must prevent fast rigid tasks from inflating raw output while starving slower deformable families.
For a run partitioned into phases $p \in \mathcal{P}$ with target batch-job weights $w_{p,f} \in \mathbb{N}_+$ for each family $f \in \mathcal{F}$, let $c_{p,f}$ be the count of valid completed batch jobs for family $f$ attributed to its dispatch-time phase $p$.
We define completed quota cycles and quota cycle rate as
\begin{equation}
  C_{\mathrm{quota}} \;=\; \sum_{p \in \mathcal{P}} \left\lfloor \min_{f \in \mathcal{F}} \frac{c_{p,f}}{w_{p,f}} \right\rfloor,
  \qquad
  R_{\mathrm{quota}} \;=\; \frac{C_{\mathrm{quota}}}{T_{\mathrm{end}}} \quad \text{[\texttt{cycles/s}]}.
  \label{eq:quota_cycle}
\end{equation}
Whereas aggregate $G_2$ (Eq.~\eqref{eq:g2}) sums valid simulation seconds across all families, $R_{\mathrm{quota}}$ tracks the bottleneck family in each phase.

Our \textbf{Anti-Thrash Affinity Dispatcher} manages $8$ persistent NUMA-pinned GPU workers (monitored via non-blocking \texttt{selectors} with configurable hang timeout and respawn) over pre-generated family queues.
Workers initialize from a uniform \texttt{2:2:2:2} split with no offline solver-cost model: the dispatcher knows only the target weights $\mathbf{w}_p$ and discovers online which families lag.

\begin{algorithm}[H]
\caption{Anti-Thrash Affinity Dispatch (\texttt{next\_job} in Continuous Quota Mode)}
\label{alg:antithrash}
\footnotesize
\raggedright
\textbf{Input} Warm family $c$, start time $t_0$, budget $T_{\mathrm{budget}}$, phase schedule $\{(t_p, \mathbf{w}_p)\}$, dispatched counts $\{d_f\}$, phase bases $\{d_f^{\mathrm{base}}\}$, active workers $\{a_f\}$, and guards $m_{\min}{=}1$, $T_{\mathrm{rem}}{=}30$\,s, $S{=}3$.
\par\textbf{NextJob}$(f)$ pops the next job from $Q_f$ or generates it deterministically if the buffer is empty.
\begin{enumerate}[label=\arabic*.,leftmargin=1.95em,itemsep=.4pt,parsep=0pt,topsep=2pt]
\item \textbf{while} true \textbf{do}
\item \hspace*{1.07em}$t \leftarrow t_{\mathrm{now}} - t_0$
\item \hspace*{1.07em}\textbf{if} $t \ge T_{\mathrm{budget}}$ \textbf{then return} $\varnothing$
\item \hspace*{1.07em}$p \leftarrow$ phase index covering $t$; on a phase change, set $\mathbf{w}\leftarrow\mathbf{w}_p$ and $d_f^{\mathrm{base}}\leftarrow d_f$ for all $f \in \mathcal{F}$.
\item \hspace*{1.07em}$\tilde{d}_f \leftarrow (d_f - d_f^{\mathrm{base}}) / w_f\;\;\forall f \in \mathcal{F}$; \quad $\tilde{d}_{\min} \leftarrow \min_{g \in \mathcal{F}} \tilde{d}_g$
\item \hspace*{1.07em}\textbf{if} $\tilde{d}_c - \tilde{d}_{\min} < S$ \textbf{then} \hfill $\triangleright$ \emph{Reuse warm scene within lead window}
\item \hspace*{2.14em}$j \leftarrow \mathrm{NextJob}(c)$; $d_c \leftarrow d_c + 1$; set $j.\mathrm{phase}\leftarrow p$; notify waiters; \textbf{return} $j$
\item \hspace*{1.07em}\textbf{end if}
\item \hspace*{1.07em}\textbf{if} $a_c > m_{\min}$ \textbf{and} $(T_{\mathrm{budget}} - t) \ge T_{\mathrm{rem}}$ \textbf{then} \hfill $\triangleright$ \emph{Protect last warm slot \& check remaining time}
\item \hspace*{2.14em}$\mathcal{E} \leftarrow \{f \in \mathcal{F}\setminus\{c\} : \tilde{d}_f - \tilde{d}_{\min} < S\}$
\item \hspace*{2.14em}\textbf{if} $\mathcal{E} \neq \varnothing$ \textbf{then}
\item \hspace*{3.21em}$f^* \leftarrow \arg\min_{f \in \mathcal{E}}\,(\tilde{d}_f,\; -w_f,\; a_f,\; f)$ \hfill $\triangleright$ \emph{Select most-lagging eligible family}
\item \hspace*{3.21em}$a_c \leftarrow a_c - 1$; $a_{f^*} \leftarrow a_{f^*} + 1$
\item \hspace*{3.21em}$j \leftarrow \mathrm{NextJob}(f^*)$; $d_{f^*} \leftarrow d_{f^*} + 1$; set $j.\mathrm{phase}\leftarrow p$; notify waiters; \textbf{return} $j$
\item \hspace*{2.14em}\textbf{end if}
\item \hspace*{1.07em}\textbf{end if}
\item \hspace*{1.07em}Wait on condition variable for $\min(0.25\,\text{s},\, \max(0.01\,\text{s},\, T_{\mathrm{budget}} - t))$
\item \textbf{end while}
\end{enumerate}
\end{algorithm}

Algorithm~\ref{alg:antithrash} limits scene rebuilds using three lightweight rules:
(1)~\textbf{bounded warm reuse}: a worker continues serving its warm family $c$ as long as its pre-dispatch normalized progress leads the slowest family by less than $S=3$ cycles;
(2)~\textbf{warm-slot preservation}: once at the lead limit, the worker may switch only if at least one other worker remains on $c$ ($a_c > m_{\min}=1$); and
(3)~\textbf{amortization horizon}: switching requires at least $T_{\mathrm{rem}}=30$\,s of remaining budget so the rebuild can pay back, selecting the most-lagging eligible family (breaking ties by larger quota weight, fewer active workers, and family ID) or waiting briefly if no switch is permitted.

\paragraph{Finite Queues.}
A worker first drains its own queue. It can then steal from a nonempty queue with no active workers or one with $a_f>0$ workers and at least $2(a_f+1)$ jobs left. The dispatcher ranks candidates by backlog times fixed priority (SAP~4, PBD~3, IPC~2, rigid~1), breaking ties by larger backlog and then descending family identifier.

\section{Experimental Evaluation}
\label{sec:eval}

We first compare durable output across solvers, then separate the effects of kernel fusion and asynchronous persistence. We examine solver variability, sustained output and recovery, scheduling under changing demand, and the cost of preserving contact information during compression.

\subsection{Experimental Protocol and End-to-End Overview}
\label{sec:eval_proto}

We pin CPUs by NUMA domain (GPUs 0--3 on NUMA~0, GPUs 4--7 on NUMA~1) and disable profilers for timing. Production benchmarks use randomized environments and at least three seeds unless stated otherwise. CV denotes the coefficient of variation.
The main durable comparisons use the \emph{Solver-Supported Dynamics Schema} (Section~\ref{sec:design_schema}). Timing includes pipeline drainage, CRC32 checksums, and atomic commitment with \texttt{fsync} (Eq.~\eqref{eq:g2}). We report raw stepping, \emph{State-Only} logging, and cloned-environment controls separately.
\begin{itemize}
  \item \textbf{Standard sweeps} check shard integrity and solver-specific validity, including final contact capacity on rigid workers and final vertex states and penetration on SAP.
  \item \textbf{Sustained 60\,s runs} check rigid contact capacity at each control step. After each run we verify all frame checksums and audit sampled physical states.
  \item \textbf{Dedicated 120\,s fleet audits} check rigid and SAP capacities at each control step and run Tier~2 verification in the background for every batch job.
\end{itemize}

\begin{table}[htbp]
\centering
\caption{End-to-end performance across Rigid (B0), SAP (B2-SAP), IPC (B2-IPC), and PBD (B3) under the Solver-Supported Dynamics Schema (env-st/s denotes environment steps per second). Ratios compare matched protocols (100-step chain: $1.794\times$ vs.\ Native-Tuned, $2.97\times$ vs.\ Native-Default; 60\,s sustained: $2.00\times$ on B3-med, $1.324\times$ on B0; IPC: 10-seed alternating paired log-ratio $t$-tests, * denotes $p < 0.05$; Fus. Sync uses fused kernels with SyncRaw. B2-SAP CR $2.15\times$).}
\label{tab:master_ablation}
\fontsize{7.2}{8.6}\selectfont
\setlength{\tabcolsep}{2.1pt}
\begin{tabular}{ll r@{\hspace{6pt}}l r c r l}
\toprule
\begin{tabular}[c]{@{}l@{}}\textbf{Workload}\\\textbf{(Regime)}\end{tabular} & \textbf{Baseline} & \begin{tabular}[c]{@{}r@{}}\textbf{Base}\\\textbf{(env-st/s)}\end{tabular} & \begin{tabular}[c]{@{}l@{}}\textbf{HetOpt}\\\textbf{Config}\end{tabular} & \begin{tabular}[c]{@{}r@{}}\textbf{HetOpt}\\\textbf{(env-st/s)}\end{tabular} & \textbf{CV} & \begin{tabular}[c]{@{}r@{}}\textbf{sim-s/}\\\textbf{GPU-hr}\end{tabular} & \begin{tabular}[c]{@{}l@{}}\textbf{Speedup /}\\\textbf{Effect}\end{tabular} \\
\midrule
B0 ContBatch (1G, G1) & Def. (S0/R0) & 18,557.7 & Guard+S1/R1 & 21,457.1 & 1.01\% & 1,544,910 & $1.156\times$ (+15.6\%) \\
B0 60\,s (8G, G2) & 60\,s SyncRaw & 240,327.2 & Dec.-L4 Zstd & 318,194.8 & 0.59\% & 2,863,754 & $1.324\times$ (CR $4.60\times$) \\
B2-sm SAP (8G, G2) & 8G SyncRaw & 4,253.0 & Cap+Dec.-L4 & 4,231.1 & 4.37\% & 38,080 & $0.995\times$ (92.8\% G1) \\
B2-sm IPC (1G, G1) & Native-Corr. & 981.8 & Dev. Bridge & 1,106.9 & 11.3\% & 79,695 & $1.132\times$ ($p{=}0.0080^*$) \\
B2-sm IPC (1G, G2) & Corr. SyncRaw & 987.3 & Bridge+Dec.-L4 & 1,191.4 & 5.6\% & 85,779 & $1.217\times$ ($p{=}0.0001^*$) \\
B2-med IPC (1G, G2) & Corr. SyncRaw & 272.3 & Bridge+Dec.-L4 & 302.0 & 11.1\% & 21,746 & $1.123\times$ (n.s., vel ok) \\
B3-med PBD (8G, G1) & Def. ($150^{3}$) & 8,218.3 & Hash+Fusion & 25,076.3 & 0.90\% & 225,687 & $3.05\times$ Def (99\% eff) \\
B3-med 100-st (8G, G2) & Def. SyncRaw & 5,436.1 & HetOpt-Full & 16,163.8 & 0.21\% & 145,474 & $2.97\times$ Def ($1.79\times$ Tun) \\
B3-med 60\,s (8G, G2) & 60\,s Fus. Sync & 9,605.8 & HetOpt-Full & 19,201.3 & 0.47\% & 172,812 & $2.00\times$ (1,414.5\,MiB/s) \\
\bottomrule
\end{tabular}
\end{table}

\paragraph{End-to-End Gains Across Solvers.}
Table~\ref{tab:master_ablation} summarizes end-to-end results across all four solver families.
On continuous-batching rigid manipulation (\texttt{B0-ContBatch}), combining the reset policy guard with asynchronous slot replenishment and lean headless resets eliminates the $-45\%$ fast-path reset regression and raises raw stepping throughput by $+15.6\%$ ($18.56\text{k} \to 21.46\text{k}$\,env-steps/s, CV $1.01\%$).
Over sustained 60\,s 8-GPU runs, \emph{Decoupled-L4} achieves a $1.324\times$ durable speedup on rigid \texttt{B0} ($240.3\text{k} \to 318.2\text{k}$\,env-steps/s) and a $2.00\times$ speedup on cloth \texttt{B3-medium} ($9{,}605.8 \to 19{,}201.3$\,env-steps/s).

Soft-body \texttt{B2-small SAP} illustrates the compute-bound side of Eq.~\eqref{eq:capacity_model}.
Across 8 GPUs, \texttt{B2-small SAP} achieves $95.5\%$ raw scaling efficiency ($4{,}558.5$\,env-steps/s), and durable throughput matches synchronous writes ($0.995\times$: $4{,}253.0 \to 4{,}231.1$\,env-steps/s, retaining $92.8\%$ of raw 8-GPU speed).
With synchronous writes, \texttt{B2-small SAP} produces $117.3$\,MiB/s, under $8\%$ of measured storage bandwidth. Here the main benefit of \emph{Decoupled-L4} is lower disk traffic. Zstd reduces the write rate to $54.3$\,MiB/s ($2.15\times$ compression).

\subsection{PBD Kernel Fusion, Full-Stack Ablation, and the 1\texorpdfstring{$\to$}{->}8 GPU Crossover}
\label{sec:eval_pbd}

\begin{figure}[t]
  \centering
  \includegraphics[width=0.90\textwidth]{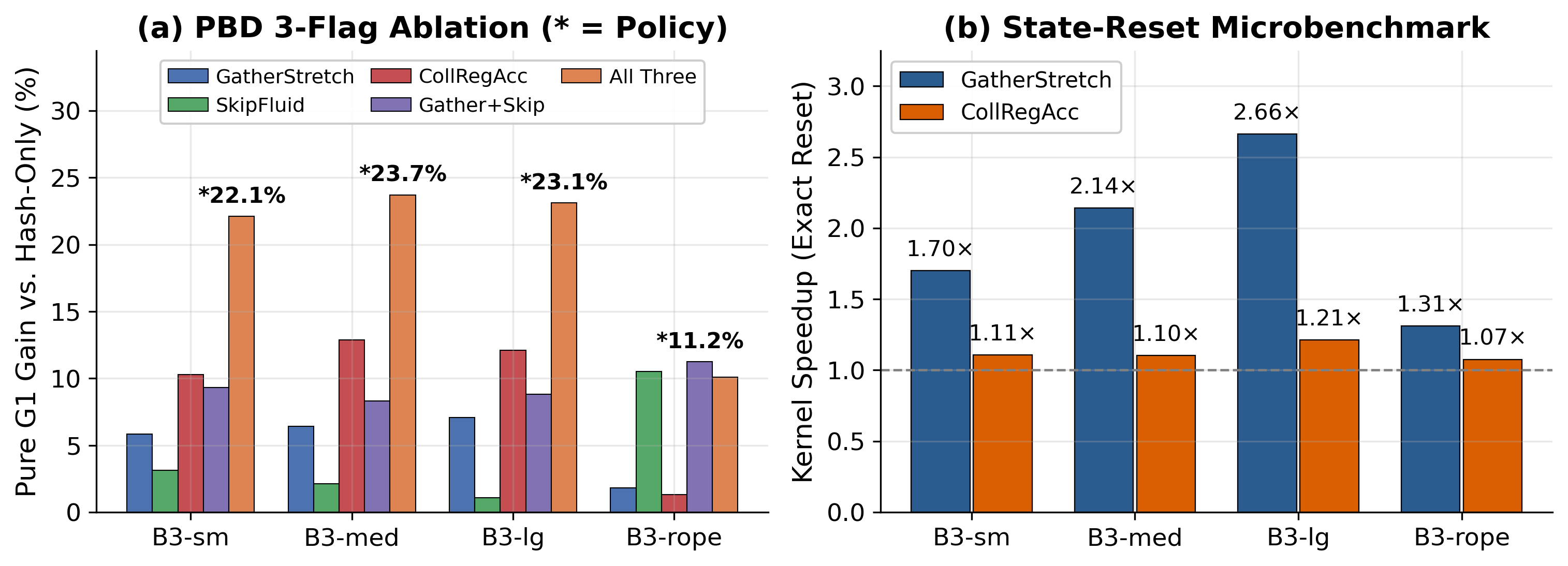}
  \caption{\textbf{PBD kernel fusion ablation and microbenchmarks.} (a)~Three-flag raw stepping gains over Hash-Only Safe ($3$ randomized seeds, all physical tolerances met; policy disables \emph{CollRegAcc} on \texttt{B3-rope}). (b)~Exact state-reset single-kernel speedups ($\le 3\times 10^{-8}$\,m parity against native kernels).}
  \label{fig:pbd_ablation}
\end{figure}

\paragraph{Pure Stepping Speedups from Fused PBD Kernels.}
Figure~\ref{fig:pbd_ablation} isolates all three PBD kernel flags across four cloth and rope scenes (full 27-row breakdown in Appendix~\ref{app:pbd}, Table~\ref{tab:pbd_3flag}).
Enabling all three kernels speeds up single-GPU cloth stepping by $+22.1\%$ (\texttt{B3-small}), $+23.7\%$ (\texttt{B3-medium}), and $+23.1\%$ (\texttt{B3-large}).
Across 8 GPUs on \texttt{B3-medium}, raw stepping scales cleanly by $+23.5\%$ ($20{,}303.2 \to 25{,}076.3$\,env-steps/s, $99.0\%$ scaling efficiency; Table~\ref{tab:b3_2x2_scaling}).
On \texttt{B3-rope}, skipping empty fluid kernels (\emph{SkipFluid}) drives most of the gain ($+10.5\%$); because adding \mbox{\emph{CollRegAcc}} atop \emph{Gather+Skip} slightly lowers throughput ($+10.08\%$ vs.\ $+11.23\%$), our scene policy selects \emph{Gather+Skip} ($+11.2\%$).

State-reset single-kernel microbenchmarks (Figure~\ref{fig:pbd_ablation}b) confirm $1.31\times$--$2.66\times$ speedups for \emph{GatherStretch} ($\le 2.98\times 10^{-8}$\,m max difference) and $1.07\times$--$1.21\times$ for \mbox{\emph{CollRegAcc}} ($\le 4.66\times 10^{-10}$\,m).
Injecting odd stretch iterations ($k{=}3$), runtime stiffness mutation, and unsupported \texttt{fp64} precision triggered clean automatic fallback to the native kernel in all three cases (Table~\ref{tab:reliability_matrix}).

\begin{table}[htbp]
\centering
\caption{Top: 100-step 8-GPU $2\times 2$ ablation on randomized B3-medium (25 frames/shard, 3 seeds; $1.794\times$ vs.\ Native-Tuned, $2.97\times$ vs.\ Native-Default; env-st/s denotes environment steps per second). Bottom: 60\,s sustained 8-GPU runs reporting durable throughput, standalone simulator-free audit time, and combined serial production+audit rate (100\% shard CRC32 + stride-sampled Tier-2 physics).}
\label{tab:main_b3_ablation}
\fontsize{7.5}{8.8}\selectfont
\setlength{\tabcolsep}{2.2pt}
\begin{tabular}{lrcrrrl}
\toprule
\textbf{Config (8 GPUs, Solver-Supp. Dyn.)} & \begin{tabular}[c]{@{}r@{}}\textbf{Prod $R_2$}\\\textbf{(env-st/s)}\end{tabular} & \textbf{CV} & \begin{tabular}[c]{@{}r@{}}\textbf{BW}\\\textbf{(MiB/s)}\end{tabular} & \begin{tabular}[c]{@{}r@{}}\textbf{Aud}\\\textbf{(s)}\end{tabular} & \begin{tabular}[c]{@{}r@{}}\textbf{Prod+Aud}\\\textbf{(env-st/s)}\end{tabular} & \begin{tabular}[c]{@{}l@{}}\textbf{Relative}\\\textbf{Speedup}\end{tabular} \\
\midrule
B3-med Native-Def ($150^{3}$, SyncRaw) & 5,436.1 & 0.90\% & 509.8 & -- & -- & $1.00\times$ Def ($0.60\times$ A) \\
A: B3-med Native-Tuned (SyncRaw) & 9,011.6 & 4.79\% & 845.0 & -- & -- & $1.000\times$ A ($1.66\times$ Def) \\
B: B3-med Kernel Only (+Fusion, Sync) & 9,554.7 & 0.89\% & 896.0 & -- & -- & $1.060\times$ A (+6.0\%) \\
C: B3-med Pipeline Only (Dec.-L4) & 15,197.0 & 0.60\% & 1,256.9 & -- & -- & $1.686\times$ A (+68.6\%) \\
D: B3-med HetOpt-Full (100-step) & 16,163.8 & 0.21\% & 1,336.5 & -- & -- & $1.794\times$ A ($2.97\times$ Def) \\
\midrule
B0 60\,s SyncRaw & 240,327.2 & 0.19\% & 465.8 & 8.0 & 212,149.6 & $1.000\times$ (60\,s base) \\
B0 60\,s Dec.-L4 Zstd & 318,194.8 & 0.59\% & 134.0 & 7.9 & 281,166.6 & $1.324\times$ prod / $1.325\times$ ser. \\
B3-med 60\,s SyncRaw & 9,605.8 & 2.61\% & 900.8 & 16.1 & 7,581.2 & $1.000\times$ (60\,s base) \\
B3-med 60\,s Dec.-L4 Zstd & 19,201.3 & 0.47\% & 1,414.5 & 46.8 & 10,905.0 & $2.00\times$ prod / $1.438\times$ ser. \\
\bottomrule
\end{tabular}
\end{table}

\begin{figure}[t]
  \centering
  \includegraphics[width=0.92\textwidth]{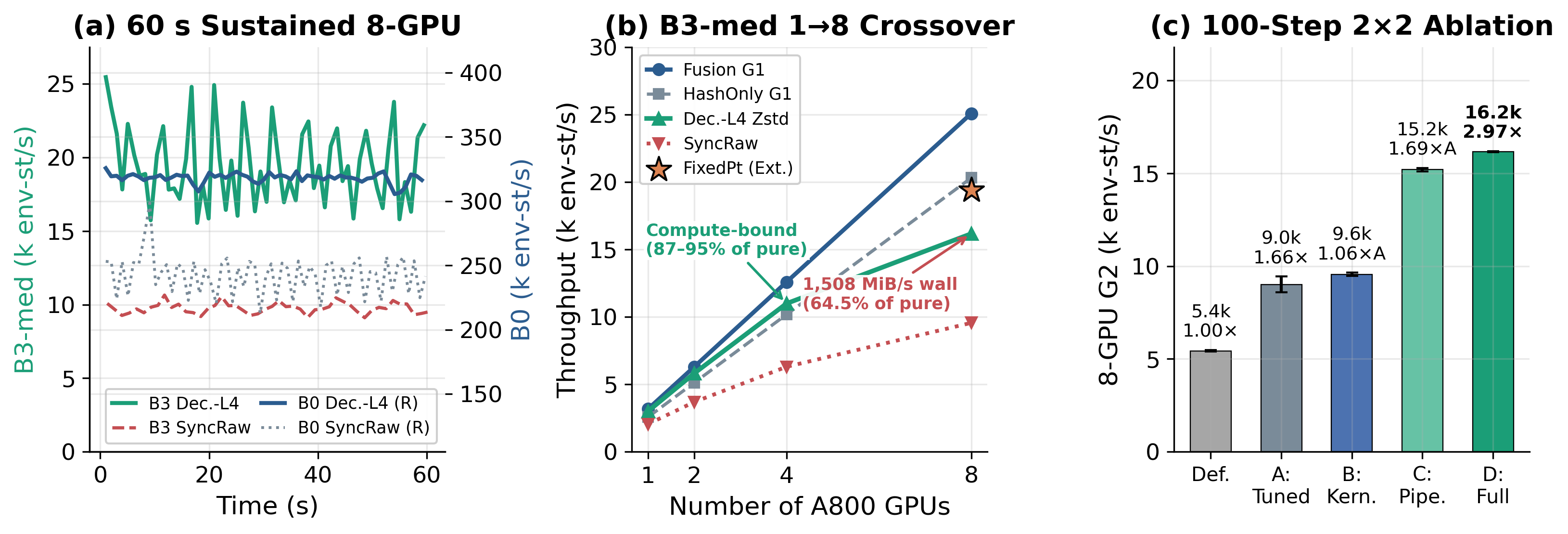}
  \caption{\textbf{Sustained 60\,s stability, 1$\to$8 GPU bottleneck crossover, and $2\times 2$ ablation.} (a)~Representative per-second rates (seed 601, rank 0 $\times 8$, \texttt{k env-steps/s}); Table~\ref{tab:sustained_60s} reports full 8-GPU totals. (b)~\texttt{B3-medium} transitions from compute-bound ($1$--$4$ GPUs, retaining $87$--$95\%$ of raw speed) to the $1{,}508$\,MiB/s disk ceiling at $8$ GPUs ($64.5\%$; star: opt-in \texttt{gpu\_fixedpoint}, Section~\ref{sec:eval_codecs}). (c)~100-step $2\times 2$ ablation ($1.794\times$ vs.\ \emph{Native-Tuned}, $2.97\times$ vs.\ \emph{Native-Default}).}
  \label{fig:sustained_scaling}
\end{figure}

\paragraph{Combining Solver Fusion and Decoupled Persistence.}
Table~\ref{tab:main_b3_ablation} (top) and Figure~\ref{fig:sustained_scaling}(c) separate solver and pipeline contributions on 8-GPU \texttt{B3-medium} ($N{=}64$, $25$ frames/shard, $3$ randomized seeds).
Starting from \emph{Native-Default} ($5{,}436.1$\,env-steps/s), hash-only grid tuning (\texttt{A: Native-Tuned}) raises output to $9{,}011.6$\,env-steps/s ($1.66\times$).
Adding kernel fusion alone (\texttt{B}) yields just $+6.0\%$ because synchronous writes stall the faster solver.
Adding \emph{Decoupled-L4} alone (\texttt{C}) yields $+68.6\%$, and combining both (\texttt{D: HetOpt-Full}) reaches $16{,}163.8$\,env-steps/s---\textbf{$1.794\times$ over \emph{Native-Tuned}} and $2.97\times$ over \emph{Native-Default}.
Decomposing persistence choices at matched shard granularity (Table~\ref{tab:state_dyn_decomp}, Figure~\ref{fig:forensics}c) shows that asynchronous raw writes add $+44.7\%$ over synchronous writes at 25 frames/shard, lossless Zstd adds a further $+18.4\%$, and streaming 25-frame vs.\ 100-frame shards under Zstd adds $+35.5\%$.

\paragraph{The Compute-to-Storage Crossover.}
The crossover estimated by Eq.~\eqref{eq:capacity_model} occurs between four and eight GPUs on \texttt{B3-medium} (Figure~\ref{fig:sustained_scaling}b and Table~\ref{tab:b3_2x2_scaling}).
At $1, 2,$ and $4$ GPUs, \emph{Decoupled-L4} stays compute-bound and retains $94.7\%, 92.3\%,$ and $87.3\%$ of raw stepping throughput ($248$--$909$\,MiB/s).
At eight GPUs, demand exceeds measured storage bandwidth. The pipeline writes $1{,}336.5$\,MiB/s ($1{,}401.4$\,MB/s), retaining $64.5\%$ of raw stepping speed. With \texttt{SyncRaw}, the retained fraction falls from $64.7\%$ on one GPU to $38.1\%$ on eight.

\subsection{IPC Paired Analysis, 60\texorpdfstring{\,}{ }s Sustained Runs, and Fault Recovery}
\label{sec:eval_sust_ipc}

\paragraph{Paired IPC Comparisons.}
On one GPU we measured raw stepping ($G_1$) and durable production ($G_2$) in separate runs using the same ten seeds and 160-step press--hold--release protocol. Within each comparison we alternated configuration order across seeds (Tables~\ref{tab:master_ablation} and~\ref{tab:ipc_paired10}, Figure~\ref{fig:ipc_sched}a). We report arithmetic means of per-seed speedup ratios and two-sided paired $t$-tests on the log ratios against zero.

On \texttt{B2-small} ($N{=}16$), the \emph{Device-Resident IPC Bridge} achieved \textbf{$1.132\times$} the raw stepping throughput of \emph{Native-Corrected} ($95\%$ CI $[1.042,1.222]$, $p{=}0.0080$).
For durable production, the bridge \emph{combined with Decoupled-L4} achieved \textbf{$1.217\times$} the throughput of \emph{Native-Corrected} with synchronous raw writes ($95\%$ CI $[1.136,1.297]$, $p{=}0.0001$). The combined configuration was faster on all ten seeds.

On \texttt{B2-medium} ($N{=}4$), the nonlinear solver in \texttt{libuipc} accounts for over $97\%$ of step time. With run-to-run CVs of $10\%$--$19\%$, neither the raw ($0.952\times$, $p{=}0.249$) nor the durable ratio ($1.123\times$, $p{=}0.093$) differs significantly from one at the $5\%$ level.
On eight GPUs, the durable comparison on \texttt{B2-small} yielded $1.096\times$ over five seeds ($p{=}0.515$). Straggler ratios of $1.13\times$--$1.46\times$ show the imbalance across ranks at synchronization barriers.

\paragraph{Sustained 60\,s Stability and Offline Audit Overhead.}
We held the solver configuration fixed and compared \texttt{SyncRaw} with \emph{Decoupled-L4} over 60\,s on eight GPUs (Table~\ref{tab:main_b3_ablation}, Figure~\ref{fig:sustained_scaling}a, and Table~\ref{tab:sustained_60s}).
\begin{itemize}
  \item \textbf{Rigid (\textmd{\texttt{B0}}):} \emph{Decoupled-L4} with Zstd sustains \textbf{$318{,}195 \pm 1{,}879$\,env-steps/s} ($1.324\times$ vs.\ 60\,s \texttt{SyncRaw}, CV $0.59\%$) with zero backpressure waits, $134.0$\,MiB/s ($140.5$\,MB/s) committed bandwidth, peak host resident set size (RSS) $2{,}028$\,MiB/rank ($1.98$\,GiB/rank; $16{,}181$\,MiB across 8 ranks, with $+20$\,MiB metadata growth over 60\,s), and at most $12$ contacts per environment per control step (capacity $64$).
  \item \textbf{Cloth (\textmd{\texttt{B3-medium}}):} \emph{Decoupled-L4} with Zstd sustains \textbf{$19{,}201 \pm 90$\,env-steps/s} ($2.00\times$ vs.\ 60\,s \texttt{SyncRaw}, CV $0.47\%$), committing $84.6$\,GiB at $1{,}414.5$\,MiB/s ($1{,}483.2$\,MB/s, $93.8\%$ of the disk ceiling) with peak RSS $1{,}644$\,MiB/rank ($1.61$\,GiB/rank; $13{,}088$\,MiB across 8 ranks). Bounded backpressure totals $928.5$ cumulative \emph{thread-seconds} across the $32$ compression threads ($8\text{ GPUs} \times 4\text{ threads}$).
\end{itemize}

After each run, \texttt{TrajectoryReader} verified every frame checksum and audited every tenth frame on \texttt{B0} and every fifth on \texttt{B3-medium}. Serial audit times for \texttt{SyncRaw} and \emph{Decoupled-L4} were $8.0$ and $7.9$\,s on rigid bodies and $16.1$ and $46.8$\,s on cloth. Including these times, throughput rose from $212.1\text{k}$ to $281.2\text{k}$\,env-steps/s on rigid bodies ($1.325\times$) and from $7.58\text{k}$ to $10.91\text{k}$\,env-steps/s on cloth ($1.438\times$).

Background audits in separate 120\,s \texttt{B4} runs passed all $305$ \emph{Proportional Static} jobs and all $242$ \emph{Anti-Thrash} jobs. Audits took $526$--$541$\,ms/job, with less than $0.6$\,ms of final waiting time. Relative to each strategy's three-run mean without auditing, $G_2$ in the single audited run was $1.3\%$ lower for \emph{Proportional Static} and $6.6\%$ lower for \emph{Anti-Thrash} (Tables~\ref{tab:sustained_60s} and~\ref{tab:b4_5strategy}).

\paragraph{Crash Consistency and Fault Recovery.}
Across all four simulator-free readers and seven injected fault modes---3-point \texttt{SIGKILL} (mid-write, mid-index, post-commit), disk-full \texttt{ENOSPC} ($0.203$\,s clean abort), compressor/writer exceptions ($0.129$--$0.158$\,s), and hung-worker detection and respawn ($2.002$\,s under a $2.0$\,s timeout)---HetOpt recovered with zero deadlocks, zero corrupted committed shards, and zero duplicate job counts (Table~\ref{tab:reliability_matrix}).

\subsection{Scheduling Heterogeneous Solvers Across 8 GPUs}
\label{sec:eval_sched}

\begin{figure}[t]
  \centering
  \includegraphics[width=0.92\textwidth]{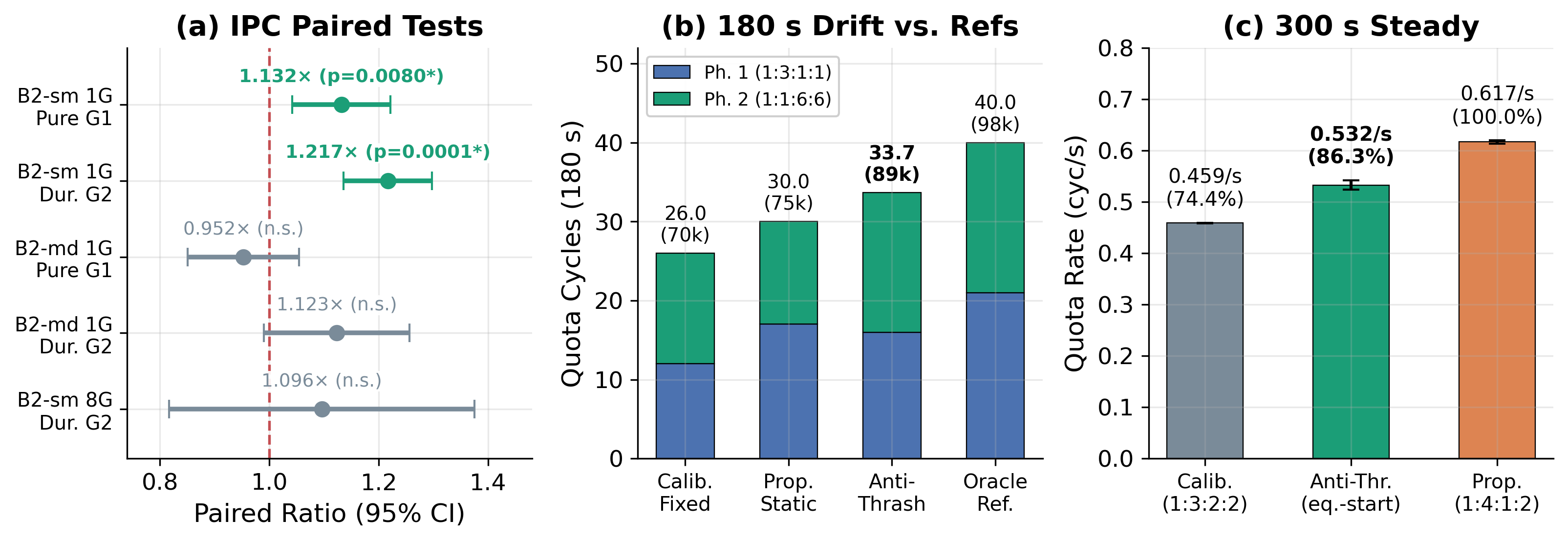}
  \caption{\textbf{IPC paired CIs and 8-GPU fleet scheduling against strong baselines.} (a)~Paired speedups and $95\%$ CIs for the bridge ($G_1$) and the bridge with Decoupled-L4 ($G_2$) ($n{=}10$ at 1 GPU, $n{=}5$ at 8 GPUs; log-ratio $t$-tests). (b)~180\,s workload drift (\texttt{1:3:1:1}$\to$\texttt{1:1:6:6}) comparing \emph{Offline-Calibrated Best Fixed}, \emph{Proportional Static}, \emph{Anti-Thrash} (equal-start), and \emph{Phase-Aware Oracle Ref.} ($35.7$\,GPU-s real rebuilds). (c)~300\,s steady amortization ($82.8\% \to 86.3\%$ of \emph{Proportional Static}).}
  \label{fig:ipc_sched}
\end{figure}

\begin{table}[htbp]
\centering
\caption{Eight-GPU scheduling over three repeats with pre-generated queues and independent IPC resets. Table~\ref{tab:b4_5strategy} supplies all 120\,s results and the first three strategies' 180\,s results. Table~\ref{tab:sched_strong_300s} supplies the other 180\,s results and all 300\,s results. Equal-start uses \texttt{2:2:2:2} with no cost prior. Gains use unrounded means. Under drift, Anti-Thrash improves on Proportional Static by $10.5\%$ in cycles/s and $19.0\%$ in $G_2$.}
\label{tab:main_sched}
\fontsize{7.5}{8.8}\selectfont
\setlength{\tabcolsep}{2.5pt}
\begin{tabular}{lcccrcr}
\toprule
\textbf{Strategy (GPU Split)} & \begin{tabular}[c]{@{}c@{}}\textbf{Steady}\\\textbf{120\,s cyc/s}\end{tabular} & \begin{tabular}[c]{@{}c@{}}\textbf{Steady}\\\textbf{300\,s cyc/s}\end{tabular} & \begin{tabular}[c]{@{}c@{}}\textbf{Drift}\\\textbf{180\,s cyc/s}\end{tabular} & \begin{tabular}[c]{@{}r@{}}\textbf{Drift 180\,s}\\\textbf{sim-s/GPU-hr}\end{tabular} & \begin{tabular}[c]{@{}c@{}}\textbf{Drift}\\\textbf{Prod\%}\end{tabular} & \begin{tabular}[c]{@{}r@{}}\textbf{Drift Sw}\\\textbf{(GPU-s)}\end{tabular} \\
\midrule
Equal Static + Barrier (2:2:2:2) & 0.285 & -- & 0.104 & 47,478 & 32.4\% & 0.0 \\
Equal Static + Async (2:2:2:2) & 0.305 & -- & 0.120 & 64,558 & 43.1\% & 0.0 \\
Naive Work-Stealing (equal-start) & 0.215 & -- & 0.142 & 64,645 & 47.8\% & 683.3 \\
\midrule
Offline-Calib. Best Fixed (1:3:2:2) & -- & 0.459 & 0.141 & 70,200 & 49.6\% & 0.0 \\
Proportional Static (1:4:1:2) & 0.603 & 0.617 & 0.166 & 74,879 & 54.4\% & 0.0 \\
Anti-Thrash Affinity (equal 2:2:2:2) & 0.499 & 0.532 & 0.183 & 89,129 & 62.0\% & 193.6 \\
\midrule
Phase-Aware Oracle Ref (real sw.) & -- & -- & 0.216 & 97,737 & 71.9\% & 35.7 \\
\bottomrule
\end{tabular}
\end{table}

\paragraph{When Adaptive Scheduling Beats Static Allocation.}
Table~\ref{tab:main_sched} and Figure~\ref{fig:ipc_sched}(b--c) evaluate 8-GPU fleet scheduling on pre-generated queues of 60--140 step jobs with independent IPC resets ($3$ repeats, $100\%$ valid batch jobs; full breakdowns in Tables~\ref{tab:b4_per_family}--\ref{tab:sched_strong_300s} and Figure~\ref{fig:b4_5strat}).

Removing wave barriers raised quota cycle rates by $7.1\%$ under steady demand and $15.8\%$ under drift (\emph{Equal Async} vs.\ \emph{Equal Barrier}).

\emph{Naive Work-Stealing} averaged $32.0$--$42.7$ scene rebuilds per run at a cost of $667.5$--$683.3$\,GPU-s. Under steady demand it achieved $0.215$\,cycles/s, below the barrier baseline's $0.285$.

We next compared \emph{Anti-Thrash Affinity}, initialized at \texttt{2:2:2:2} without a solver-cost prior, with cost-aware static allocations and a phase-aware oracle.
\begin{itemize}
  \item \textbf{Drifting demand (180\,s).} At 80\,s the quota changed from \texttt{1:3:1:1} to \texttt{1:1:6:6}. The \emph{Offline-Calibrated Best Fixed} split (\texttt{1:3:2:2}) completed $26.0$ cycles. Its single-GPU calibration underestimated IPC speed during fleet execution. \emph{Proportional Static} (\texttt{1:4:1:2}) completed $30.0$ cycles and \emph{Anti-Thrash} completed \textbf{$33.7$}. The latter delivered $89.1\text{k}$\,sim-s/GPU-hr, $27.0\%$ more than the calibrated split and $91.2\%$ of the oracle's output ($97.7\text{k}$, $40.0$ cycles, $35.7$\,GPU-s spent rebuilding). Its quota cycle rate exceeded the calibrated split's by $30.0\%$.
  \item \textbf{Steady demand (120 and 300\,s).} With a fixed \texttt{1:1:1:1} quota, \emph{Anti-Thrash} reached $82.8\%$ of the \emph{Proportional Static} cycle rate at 120\,s and \textbf{$86.3\%$} at 300\,s. At 300\,s it exceeded the calibrated split by $16.0\%$ but still spent $357.0$\,GPU-s on $17.7$ switches, up from $8.0$ switches at 120\,s (Tables~\ref{tab:b4_5strategy} and~\ref{tab:sched_strong_300s}).
\end{itemize}
\emph{Proportional Static} led at both steady durations. Under drift the ranking reversed. \emph{Anti-Thrash} delivered \textbf{$19.0\%$ higher $G_2$} and a \textbf{$10.5\%$ higher quota cycle rate} than \emph{Proportional Static}. The gains differ because $G_2$ counts simulated time across all families, while the slowest family limits each phase's quota progress (Eq.~\eqref{eq:quota_cycle}).

\subsection{Extended Trade-Off: Bypassing the Disk Wall with Hybrid Codecs}
\label{sec:eval_codecs}

Because lossless Zstd-1 achieves only $1.13\times$ compression on randomized cloth (\texttt{B3-medium}), we screened nine lossless, lossy, and hybrid codecs on randomized \texttt{B3-medium} and \texttt{B2-small SAP} ($647{,}986$ non-zero contact impulses; Table~\ref{tab:diverse_codecs} and Figure~\ref{fig:codecs}).

Pure lossy codecs drop \texttt{B2-SAP} contact \texttt{support\_recall} to $0.4339$ by quantizing small contact impulses to zero.
Our two hybrid backends---\textbf{Hybrid Fixed-Point} ($3.39\times$) and \textbf{Hybrid Closed-Loop} ($5.52\times$)---quantize kinematics while keeping contact impulses under lossless Zstd-1, restoring exact \texttt{support\_recall} $= 1.0000$ (\texttt{imp\_abs\_max} $= 0.0$) and meeting tight absolute/RMSE bounds ($\le 10^{-5}$\,m position, $\le 10^{-4}$\,m/s velocity).
Because uniform-step quantization still exceeds our strict near-zero relative velocity tolerance ($0.100$ vs.\ $5\times 10^{-4}$), \textbf{lossless Zstd-1 remains the default under the strict contract}.

For workloads that tolerate absolute/RMSE kinematic quantization, an opt-in 8-GPU \texttt{B3-medium} run with \texttt{gpu\_fixedpoint} ($r{=}2.00\times$) pushes Eq.~\eqref{eq:capacity_model}'s storage term above 8-GPU stepping speed, achieving \textbf{$19{,}373.2 \pm 76.97$\,env-steps/s} (CV $0.40\%$)---\textbf{$77.3\%$ of raw 8-GPU speed} and \textbf{$+19.9\%$ above lossless \emph{Decoupled-L4}}---while lowering disk traffic to $908.4$\,MiB/s ($952.5$\,MB/s).

\section{Related Work}
\label{sec:related}

\paragraph{GPU Physics Simulators and Parallel PBD.}
Parallel GPU simulators have accelerated robot learning rollouts, including Isaac Gym~\citep{makoviychuk2021isaacgym}, Orbit and Isaac Lab~\citep{mittal2023orbit,mittal2025isaaclab} (coupling GPU physics with multimodal data pipelines), Brax~\citep{freeman2021brax}, MuJoCo and MuJoCo Playground~\citep{todorov2012mujoco,zakka2025mujoco}, NVIDIA Warp~\citep{macklin2022warp}, and Taichi~\citep{hu2019taichi}.
Multi-physics frameworks such as Genesis~\citep{genesis2024} unite rigid articulation with SAP~\citep{castro2023sap}, IPC and Affine Body Dynamics (ABD)~\citep{li2020ipc,lan2022abd,libuipc2024}, and Extended Position-Based Dynamics (XPBD)~\citep{macklin2016xpbd}.
Within GPU PBD, unified Jacobi solvers~\citep{macklin2014unified}, PBD surveys~\citep{bender2015pbd}, graph-colored Gauss--Seidel schemes such as Vivace~\citep{fratarcangeli2016vivace}, and GPU studies of node-centric vs.\ constraint-centric updates~\citep{va2023pbd} established conflict-free parallel projection in computer graphics.
Building on node-centric PBD formulations, HetOpt integrates a runtime-guarded, Genesis-equivalent ping-pong gather kernel and traces how solver acceleration shifts multi-GPU bottlenecks into durable storage.

\paragraph{Robotics Data Generation, Scientific I/O, and Trajectory Compression.}
Real-world manipulation corpora~\citep{oneill2024oxe,khazatsky2024droid} and physical benchmarks such as Physion~\citep{bear2021physion} have spurred automated generators like MimicGen~\citep{mandlekar2023mimicgen}, which synthesizes demonstrations via task-level replay; HetOpt operates one layer below to maximize durable multi-solver trajectory output on disk.
Whereas ML input loaders such as \texttt{tf.data}~\citep{murray2021tfdata} stream from storage to GPUs during training, trajectory production streams in reverse---from GPUs to storage---under crash-consistency constraints.
In scientific computing, ADIOS~2~\citep{godoy2020adios2} provides self-describing asynchronous I/O for large-scale simulations; HetOpt adapts these principles to multi-solver robotics by combining CUDA staging rings with explicit per-solver channel contracts, simulator-free verification, and atomic shard recovery.
Zstandard~\citep{collet2021rfc8878} preserves sparse contact impulses exactly. GPU compressors such as cuSZ~\citep{tian2020cusz} bound reconstruction error, but an error bound alone does not guarantee that every nonzero impulse remains nonzero. We quantify how cloning affects compression and test hybrid codecs that quantize kinematics while storing contacts losslessly.

\paragraph{Multi-GPU Scheduling and Work-Stealing.}
Classical work-stealing~\citep{blumofe1999workstealing} balances irregular tasks when context switches are inexpensive.
Deep-learning cluster schedulers such as Gandiva~\citep{xiao2018gandiva} exploit periodic training-iteration boundaries and low-overhead checkpointing to pack, time-slice, and migrate jobs efficiently.
Heterogeneous physics production faces $15$--$30$\,s solver reconstruction costs and coupled multi-family quotas, which \emph{Anti-Thrash Affinity} addresses via a bounded lead window, warm-slot preservation, and an amortization horizon guard.

\section{Limitations and Conclusion}
\label{sec:conclusion}

\subsection*{Limitations}
\textbf{Simulator and hardware.} Our experiments use Genesis~\citep{genesis2024} and \texttt{libuipc}~\citep{libuipc2024} on NVIDIA A800 GPUs. The solver kernels depend on memory layout and compiler behavior. For example, SAP's dynamic loops launch kernels from the host on \texttt{sm\_80}. Moving those loops onto the device using conditional CUDA graphs on newer hardware remains an open experiment.

\textbf{Storage and workload.} The $1{,}508.1$\,MiB/s write ceiling is specific to our shared local NVMe volume. Parallel filesystems and object stores differ in metadata costs and commit semantics. Our headless runs use scripted controls and record physics states. Multi-view RGB-D rendering, video encoding, and online policy inference would add work that could shift the limiting stage.

\subsection*{Conclusion}
On eight A800 GPUs, faster cloth simulation exposed a storage bottleneck that cloned environments largely concealed. With randomized initial states, kernel fusion alone raised durable throughput by $6.0\%$ over the tuned native baseline. Combining fusion with \emph{Decoupled-L4} raised it to $1.79\times$ that baseline ($2.97\times$ the default). Over 60\,s, asynchronous persistence delivered $2.00\times$ the throughput of synchronous writes on cloth and $1.324\times$ on rigid bodies.

In the mixed fleet, a scene rebuild could take longer than the job that triggered it. Static proportional allocation led under steady demand. When quotas changed, \emph{Anti-Thrash Affinity} limited rebuilds while redirecting workers to lagging solvers, improving durable output by $19.0\%$ and the quota cycle rate by $10.5\%$ over that static allocation.

%===============================================================================
\clearpage
\bibliography{references}

%===============================================================================
\clearpage
\appendix
%===============================================================================
\section{Solver-Supported Dynamics Schema and Binary Shard Format}
\label{app:schema}

The \texttt{hetopt\_schema\_v2} format decouples channel metadata from frame payloads: each dataset commits one atomic \texttt{schema\_<id>.json} descriptor, and every \texttt{GHET0002} frame begins with a 48\,B header storing the format identifier and version, episode ID, step index, payload length, CRC32 checksum, schema hash, simulation time, and slot generation.

Table~\ref{tab:schema_matrix} lists the channels exported under the \emph{Solver-Supported Dynamics Schema}, whereas the \emph{State-Only} tier records kinematics and static context. For \texttt{B3-PBD}, metadata explicitly marks \texttt{contact\_impulse} as unsupported and binary payloads carry only particle positions and velocities.

\begin{table}[H]
\centering
\caption{Channel support matrix under the \emph{Solver-Supported Dynamics Schema}, verified by the standalone simulator-free \texttt{TrajectoryReader} (zero simulator or PyTorch imports).}
\label{tab:schema_matrix}
\small
\renewcommand{\arraystretch}{1.16}
\setlength{\tabcolsep}{3.2pt}
\begin{tabularx}{\textwidth}{l c c >{\raggedright\arraybackslash}X >{\raggedright\arraybackslash}p{3.0cm}}
\toprule
\textbf{Family} & \textbf{Batch / $\Delta t$} & \textbf{Ch.} & \textbf{Exported channels} & \textbf{Omitted channels} \\
\midrule
B0 (Rigid) & 128 / 0.02\,s & 11 & Links pos/vel, DOFs pos/vel, 3 cubes pos/quat/vel, action cmd, contact count and position, final-substep force $\times\,\Delta t_{\mathrm{control}}$ & None in schema \\
B2-SAP & 32 / 0.02\,s & 8 & FEM verts pos/vel, platen pos/quat/vel, force cmd, normal impulse, FEM vertex impulse & None in schema \\
B2-IPC & 16, 4 / 0.02\,s & 7 & Authoritative FEM verts pos/vel, rigid qpos/vel, target qpos, ABD coupling force/torque$\cdot\Delta t$ & None in schema \\
B3-PBD & 32--128 / 0.02\,s & 2 & Cloth or rope particle positions and velocities ($6{,}292{,}992$\,B/step at $N{=}64$) & Contact impulse \\
\bottomrule
\end{tabularx}
\end{table}

%===============================================================================
\clearpage
\section{Complete PBD Ablation, Physics Audit, and 1\texorpdfstring{$\to$}{->}8 GPU Scaling}
\label{app:pbd}

Table~\ref{tab:pbd_3flag} reports the full three-flag PBD kernel ablation across all four scenes, and Table~\ref{tab:b3_2x2_scaling} details the 8-GPU $2\times 2$ ablation, 1$\to$8 GPU scaling curves on \texttt{B3-medium}, and 8-GPU \texttt{B2-small SAP} baselines.

\paragraph{SAP host-loop profiling.}
Across 20 steps on A800, native \texttt{B2-small SAP} issued $138{,}550$ \texttt{cuLaunchKernel} calls, $21{,}368$ \texttt{cuMemcpyDtoHAsync} calls, $21{,}368$ \texttt{cuStreamSynchronize} calls, and zero \texttt{cuGraphLaunch} calls. Python-level graph batching spent $688.8$\,ms in synchronous device-to-host copies, increasing 20-step wall time from $1.52$\,s (native) to $1.74$\,s (graph batching) and $2.70$\,s (serial active-set compaction). Keeping the native path matches upstream vertex positions exactly, with throughput within $+0.14\%$ on \texttt{B2-small} and $-0.04\%$ on \texttt{B2-medium} (the small regression test uses $1{,}024$ collision pairs vs.\ $2{,}048$ in production).

\paragraph{PBD boundary and neighbor audits.}
At step 100 of \texttt{B3-small} ($N{=}1$, seed 202601), shrinking physical domain bounds alongside the hash grid altered boundary collisions, producing $312.1$\,mm RMS position drift and $0.207$ p99 strain error relative to defaults. Tuning only hash resolution and cell size preserved the original $(-100,-100,0)$ to $(100,100,100)$ domain bounds and yielded $2.2$\,mm RMS difference (comparable to $0.9$\,mm from a $10^{-6}$\,m initial perturbation under native settings). Across 300-step multi-seed audits of \texttt{B3-small} and \texttt{B3-medium} (seeds 202701--202703 with randomized offset, tilt, and lateral velocity; slots 0--3 of eight environments sampled at steps 15, 50, 100, 150, 200, and 300), we observed zero missed neighbor pairs, zero hash wrap aliases, and $0.000$\,m maximum ground/sphere penetration (tolerance $0.02$\,m).

\begin{table}[H]
\centering
\caption{Complete PBD kernel ablation from heterogeneous Native-Default ($150^{3}$ grid) through Hash-Only Safe Tuning to independent kernel flags (GatherStretch, SkipFluid, CollRegAcc). Policy disables CollRegAcc on B3-rope where Gather+SkipFluid outperforms All-Three.}
\label{tab:pbd_3flag}
\fontsize{7.2}{8.4}\selectfont
\setlength{\tabcolsep}{2.3pt}
\renewcommand{\arraystretch}{0.92}
\begin{tabular}{llrcrrccc}
\toprule
\begin{tabular}[c]{@{}l@{}}\textbf{Scene}\\\textbf{(Batch)}\end{tabular} & \begin{tabular}[c]{@{}l@{}}\textbf{Variant}\\\textbf{(G/S/C)}\end{tabular} & \begin{tabular}[c]{@{}r@{}}\textbf{Pure $R_1$}\\\textbf{(env-steps/s)}\end{tabular} & \textbf{CV} & \begin{tabular}[c]{@{}r@{}}\textbf{sim-s/}\\\textbf{GPU-hr}\end{tabular} & \textbf{vs Safe} & \textbf{vs Def} & \begin{tabular}[c]{@{}c@{}}\textbf{l2@15}\\\textbf{(m)}\end{tabular} & \textbf{Policy} \\
\midrule
B3-small (128) & Native-Def. ($150^{3}$) & 1,275.9 $\pm$ 0.8 & 0.06\% & 91,862 & -- & $1.00\times$ & -- &  \\
B3-small (128) & Native-Tuned Safe (0/0/0) & 9,710.3 $\pm$ 37.9 & 0.39\% & 699,143 & +0.00\% & $7.61\times$ & $0.0$ &  \\
B3-small (128) & GatherStretch (1/0/0) & 10,277.9 $\pm$ 80.0 & 0.78\% & 740,011 & +5.85\% & $8.06\times$ & $2.54\times 10^{-5}$ &  \\
B3-small (128) & SkipFluid (0/1/0) & 10,013.3 $\pm$ 46.6 & 0.47\% & 720,955 & +3.12\% & $7.85\times$ & $3.75\times 10^{-5}$ &  \\
B3-small (128) & CollRegAcc (0/0/1) & 10,709.0 $\pm$ 30.7 & 0.29\% & 771,046 & +10.28\% & $8.39\times$ & $2.49\times 10^{-5}$ &  \\
B3-small (128) & Gather + Skip (1/1/0) & 10,616.2 $\pm$ 58.7 & 0.55\% & 764,365 & +9.33\% & $8.32\times$ & $3.18\times 10^{-5}$ &  \\
B3-small (128) & All Three Fused (1/1/1) & 11,856.0 $\pm$ 37.1 & 0.31\% & 853,633 & +22.10\% & $9.29\times$ & $4.48\times 10^{-5}$ & Optimal \\
\midrule
B3-medium (64) & Native-Def. ($150^{3}$) & 1,032.3 $\pm$ 0.2 & 0.02\% & 74,324 & -- & $1.00\times$ & -- &  \\
B3-medium (64) & Native-Tuned Safe (0/0/0) & 2,560.7 $\pm$ 8.0 & 0.31\% & 184,369 & +0.00\% & $2.48\times$ & $0.0$ &  \\
B3-medium (64) & GatherStretch (1/0/0) & 2,725.0 $\pm$ 11.2 & 0.41\% & 196,202 & +6.42\% & $2.64\times$ & $4.08\times 10^{-4}$ &  \\
B3-medium (64) & SkipFluid (0/1/0) & 2,614.7 $\pm$ 8.9 & 0.34\% & 188,260 & +2.11\% & $2.53\times$ & $3.27\times 10^{-4}$ &  \\
B3-medium (64) & CollRegAcc (0/0/1) & 2,890.0 $\pm$ 5.1 & 0.18\% & 208,082 & +12.86\% & $2.80\times$ & $4.76\times 10^{-4}$ &  \\
B3-medium (64) & Gather + Skip (1/1/0) & 2,773.2 $\pm$ 4.9 & 0.18\% & 199,671 & +8.30\% & $2.69\times$ & $3.97\times 10^{-4}$ &  \\
B3-medium (64) & All Three Fused (1/1/1) & 3,167.8 $\pm$ 5.1 & 0.16\% & 228,080 & +23.71\% & $3.07\times$ & $4.39\times 10^{-4}$ & Optimal \\
\midrule
B3-large (32) & Native-Tuned Safe (0/0/0) & 778.8 $\pm$ 0.5 & 0.07\% & 56,074 & +0.00\% & n/a & $0.0$ &  \\
B3-large (32) & GatherStretch (1/0/0) & 833.7 $\pm$ 0.8 & 0.09\% & 60,028 & +7.05\% & n/a & $5.57\times 10^{-7}$ &  \\
B3-large (32) & SkipFluid (0/1/0) & 787.2 $\pm$ 1.1 & 0.13\% & 56,676 & +1.07\% & n/a & $5.55\times 10^{-7}$ &  \\
B3-large (32) & CollRegAcc (0/0/1) & 873.0 $\pm$ 0.3 & 0.04\% & 62,859 & +12.10\% & n/a & $5.55\times 10^{-7}$ &  \\
B3-large (32) & Gather + Skip (1/1/0) & 847.4 $\pm$ 1.5 & 0.18\% & 61,010 & +8.80\% & n/a & $5.59\times 10^{-7}$ &  \\
B3-large (32) & All Three Fused (1/1/1) & 958.7 $\pm$ 1.8 & 0.18\% & 69,030 & +23.10\% & n/a & $5.59\times 10^{-7}$ & Optimal \\
\midrule
B3-rope (128) & Native-Def. ($150^{3}$) & 1,348.0 $\pm$ 0.6 & 0.05\% & 97,055 & -- & $1.00\times$ & -- &  \\
B3-rope (128) & Native-Tuned Safe (0/0/0) & 13,641.0 $\pm$ 52.3 & 0.38\% & 982,155 & +0.00\% & $10.12\times$ & $0.0$ &  \\
B3-rope (128) & GatherStretch (1/0/0) & 13,888.1 $\pm$ 48.7 & 0.35\% & 999,941 & +1.81\% & $10.30\times$ & $6.51\times 10^{-7}$ &  \\
B3-rope (128) & SkipFluid (0/1/0) & 15,075.7 $\pm$ 52.7 & 0.35\% & 1,085,453 & +10.52\% & $11.18\times$ & $4.49\times 10^{-7}$ &  \\
B3-rope (128) & CollRegAcc (0/0/1) & 13,820.1 $\pm$ 112.1 & 0.81\% & 995,046 & +1.31\% & $10.25\times$ & $5.93\times 10^{-7}$ &  \\
B3-rope (128) & Gather + Skip (1/1/0) & 15,173.0 $\pm$ 116.2 & 0.77\% & 1,092,459 & +11.23\% & $11.26\times$ & $7.11\times 10^{-7}$ & Optimal \\
B3-rope (128) & All Three Fused (1/1/1) & 15,016.7 $\pm$ 273.4 & 1.82\% & 1,081,203 & +10.08\% & $11.14\times$ & $4.54\times 10^{-7}$ &  \\
\bottomrule
\end{tabular}
\end{table}

\begin{landscape}
\begin{table}[p]
\centering
\caption{3-seed $2\times 2$ full-stack ablation (25 frames/shard) and 1/2/4/8-GPU scaling curves for B3-medium (showing the 4$\to$8 GPU compute-to-storage crossover at 1,508\,MiB/s), alongside 8-GPU B2-small SAP baselines.}
\label{tab:b3_2x2_scaling}
\fontsize{7.5}{8.6}\selectfont
\setlength{\tabcolsep}{3.5pt}
\renewcommand{\arraystretch}{0.95}
\begin{tabular}{llcrcrccl}
\toprule
\textbf{Group} & \textbf{Configuration} & \textbf{GPUs} & \begin{tabular}[c]{@{}r@{}}\textbf{Throughput}\\\textbf{(env-steps/s)}\end{tabular} & \textbf{CV} & \begin{tabular}[c]{@{}r@{}}\textbf{sim-s/}\\\textbf{GPU-hr}\end{tabular} & \begin{tabular}[c]{@{}c@{}}\textbf{BW}\\\textbf{(MiB/s / MB/s)}\end{tabular} & \begin{tabular}[c]{@{}c@{}}\textbf{Scale Eff /}\\\textbf{CR}\end{tabular} & \begin{tabular}[c]{@{}l@{}}\textbf{G2/G1 or}\\\textbf{vs A}\end{tabular} \\
\midrule
Chain & Native-Default ($150^{3}$) + SyncRaw & 8 & 5,436.1 $\pm$ 48.9 & 0.90\% & 48,925 & 509.8 / 534.5 & -- & $0.603\times$ vs A ($1.00\times$ Def) \\
\midrule
8G $2\times 2$ & A: Native-Tuned (HashOnly + SyncRaw) & 8 & 9,011.6 $\pm$ 431.9 & 4.79\% & 81,104 & 845.0 / 886.1 & -- & $1.000\times$ (+0.0\%) \\
8G $2\times 2$ & B: Kernel Only (+PBD Fusion, SyncRaw) & 8 & 9,554.7 $\pm$ 85.5 & 0.89\% & 85,993 & 896.0 / 939.5 & -- & $1.060\times$ (+6.0\%) \\
8G $2\times 2$ & C: Pipeline Only (HashOnly + Dec.-L4) & 8 & 15,197.0 $\pm$ 91.0 & 0.60\% & 136,773 & 1,256.9 / 1,317.9 & -- & $1.686\times$ (+68.6\%) \\
8G $2\times 2$ & D: HetOpt-Full (PBD Fusion + Dec.-L4) & 8 & 16,163.8 $\pm$ 33.8 & 0.21\% & 145,474 & 1,336.5 / 1,401.4 & -- & $1.794\times$ (+79.4\%) ($2.97\times$ Def) \\
\midrule
Scaling & HashOnly Pure G1 & 1 & 2,564.0 $\pm$ 14.5 & 0.57\% & 184,609 & 0.0 / 0.0 & 100.0\% & Pure G1 \\
Scaling & HashOnly Pure G1 & 2 & 5,113.6 $\pm$ 29.1 & 0.57\% & 184,089 & 0.0 / 0.0 & 99.7\% & Pure G1 \\
Scaling & HashOnly Pure G1 & 4 & 10,173.2 $\pm$ 137.0 & 1.35\% & 183,118 & 0.0 / 0.0 & 99.2\% & Pure G1 \\
Scaling & HashOnly Pure G1 & 8 & 20,303.2 $\pm$ 194.6 & 0.96\% & 182,729 & 0.0 / 0.0 & 99.0\% & Pure G1 \\
Scaling & PBD Fusion Pure G1 & 1 & 3,167.5 $\pm$ 8.4 & 0.27\% & 228,061 & 0.0 / 0.0 & 100.0\% & Pure G1 \\
Scaling & PBD Fusion Pure G1 & 2 & 6,292.0 $\pm$ 76.6 & 1.22\% & 226,512 & 0.0 / 0.0 & 99.3\% & Pure G1 \\
Scaling & PBD Fusion Pure G1 & 4 & 12,583.1 $\pm$ 92.1 & 0.73\% & 226,495 & 0.0 / 0.0 & 99.3\% & Pure G1 \\
Scaling & PBD Fusion Pure G1 & 8 & 25,076.3 $\pm$ 224.9 & 0.90\% & 225,687 & 0.0 / 0.0 & 99.0\% & Pure G1 \\
Scaling & PBD Fusion + SyncRaw & 1 & 2,050.9 $\pm$ 58.5 & 2.85\% & 147,661 & 192.3 / 201.7 & 100.0\% & G2/G1 64.7\% \\
Scaling & PBD Fusion + SyncRaw & 2 & 3,683.0 $\pm$ 106.3 & 2.89\% & 132,587 & 345.4 / 362.1 & 89.8\% & G2/G1 58.5\% \\
Scaling & PBD Fusion + SyncRaw & 4 & 6,297.4 $\pm$ 64.7 & 1.03\% & 113,354 & 590.5 / 619.2 & 76.8\% & G2/G1 50.0\% \\
Scaling & PBD Fusion + SyncRaw & 8 & 9,554.7 $\pm$ 85.5 & 0.89\% & 85,993 & 896.0 / 939.5 & 58.2\% & G2/G1 38.1\% \\
Scaling & PBD Fusion + Dec.-L4 & 1 & 2,999.4 $\pm$ 4.4 & 0.15\% & 215,954 & 248.1 / 260.1 & 100.0\% & G2/G1 94.7\% \\
Scaling & PBD Fusion + Dec.-L4 & 2 & 5,806.8 $\pm$ 4.8 & 0.08\% & 209,046 & 480.3 / 503.7 & 96.8\% & G2/G1 92.3\% \\
Scaling & PBD Fusion + Dec.-L4 & 4 & 10,986.4 $\pm$ 85.2 & 0.78\% & 197,754 & 909.1 / 953.2 & 91.6\% & G2/G1 87.3\% \\
Scaling & PBD Fusion + Dec.-L4 & 8 & 16,163.8 $\pm$ 33.8 & 0.21\% & 145,474 & 1,336.5 / 1,401.4 & 67.4\% & G2/G1 64.5\% \\
\midrule
SAP Sym. & B2-SAP 1G Pure G1 & 1 & 596.4 $\pm$ 10.4 & 1.75\% & 42,938 & 0.0 / 0.0 & -- & 1G ref \\
SAP Sym. & B2-SAP 8G Pure G1 & 8 & 4,558.5 $\pm$ 167.8 & 3.68\% & 41,026 & 0.0 / 0.0 & -- & 100.0\% of 8G G1 \\
SAP Sym. & B2-SAP 1G SyncRaw & 1 & 539.8 $\pm$ 20.0 & 3.70\% & 38,865 & 14.9 / 15.6 & CR $1.00\times$ & 1G ref \\
SAP Sym. & B2-SAP 8G SyncRaw & 8 & 4,253.0 $\pm$ 125.0 & 2.94\% & 38,277 & 117.3 / 123.0 & CR $1.00\times$ & 93.3\% of 8G G1 \\
SAP Sym. & B2-SAP 8G Dec.-L4 Zstd & 8 & 4,231.1 $\pm$ 184.9 & 4.37\% & 38,080 & 54.3 / 56.9 & CR $2.15\times$ & 92.8\% of 8G G1 \\
\bottomrule
\end{tabular}
\end{table}
\end{landscape}

%===============================================================================
\section{60\texorpdfstring{\,}{ }s Sustained Telemetry, Granularity Attribution, IPC Paired Details, and Verification Matrix}
\label{app:sustained}

\begin{figure}[H]
  \centering
  \includegraphics[width=\textwidth]{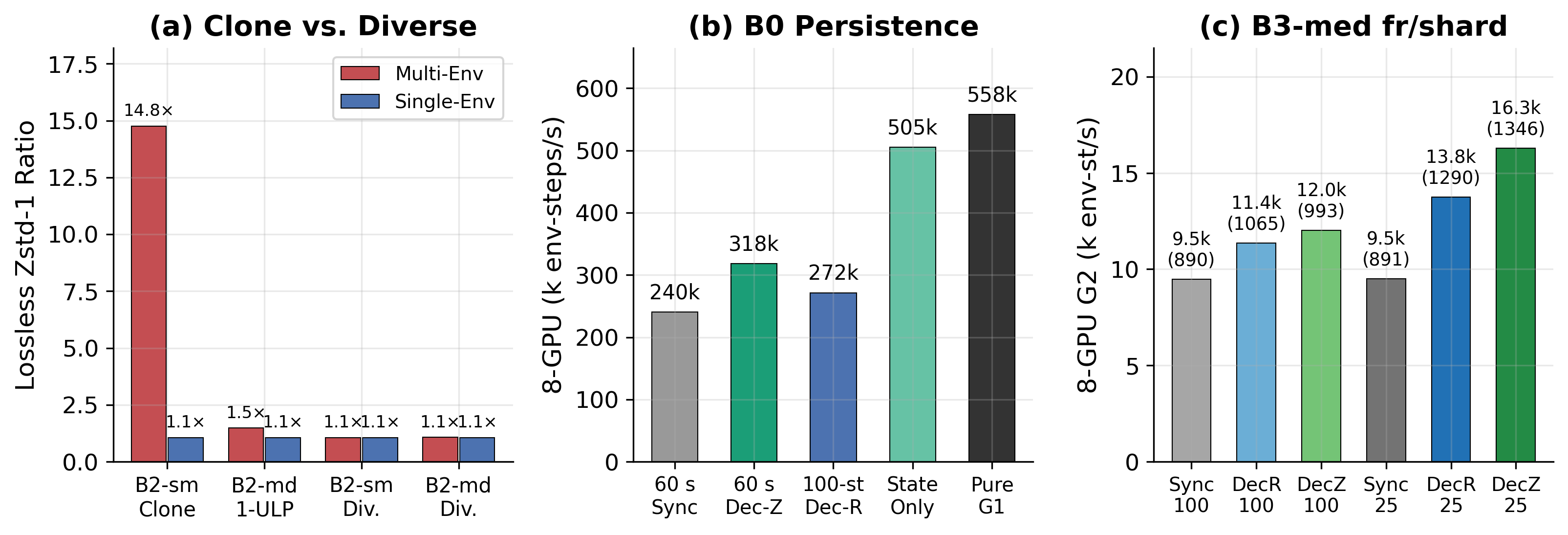}
  \caption{\textbf{Compression forensics and matched shard-granularity attribution.} (a)~Cloned \texttt{B2-small IPC} collapses $16$ identical copies ($14.75\times$), while 1-ULP GPU reduction divergence on denser \texttt{B2-medium} drops it to $1.48\times$; randomized trajectories converge to $1.07\times$. (b)~\texttt{B0} 8-GPU throughput across 60\,s sustained, \emph{State-Only}, and pure $G_1$. (c)~Matched $25$ vs.\ $100$ frames/shard granularity separating async overlap ($+44.7\%$), streaming shard flush ($+35.5\%$), and lossless Zstd-1.}
  \label{fig:forensics}
\end{figure}

\begin{figure}[H]
  \centering
  \includegraphics[width=0.76\textwidth]{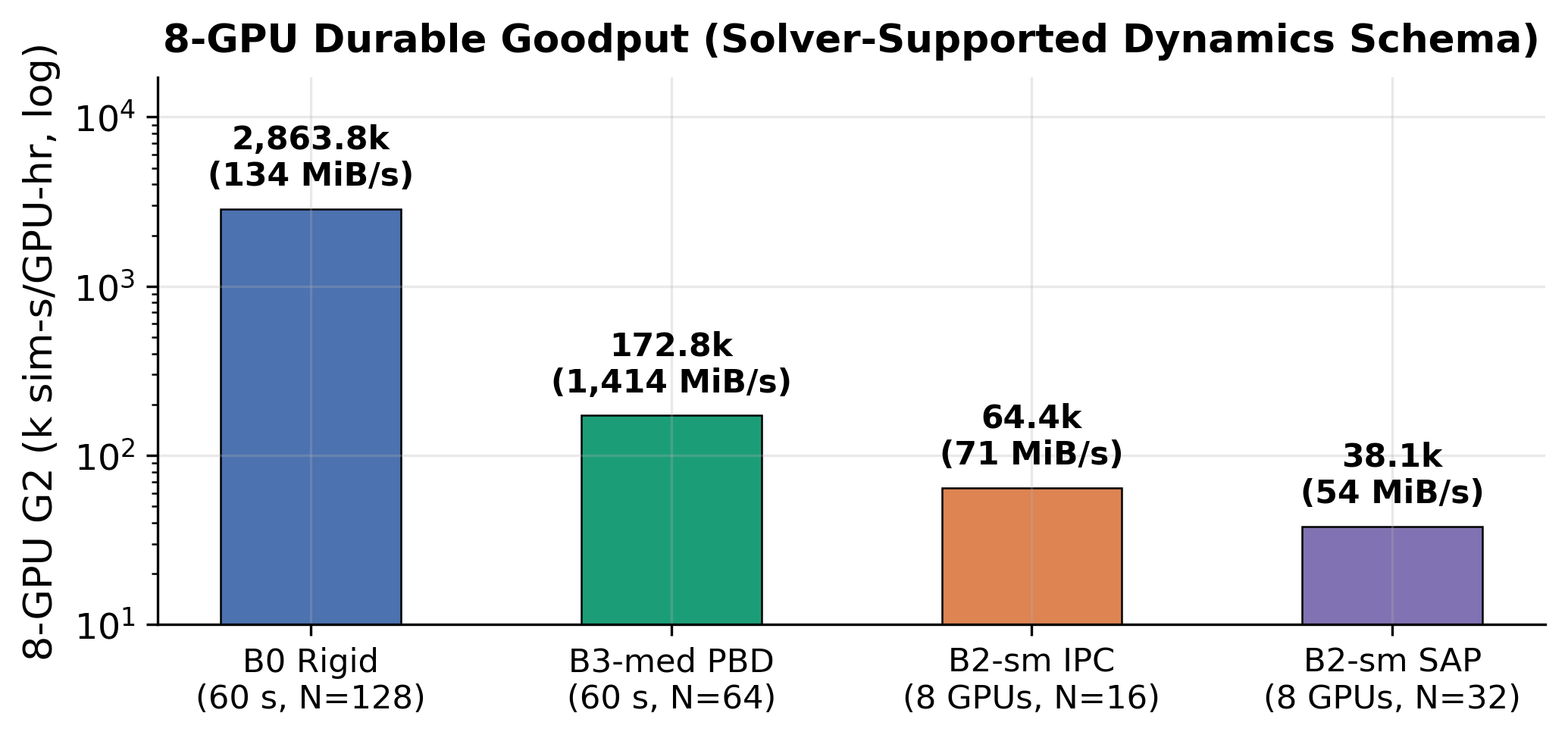}
  \caption{\textbf{8-GPU durable goodput overview across all four solver families.} Log-scale durable goodput (\texttt{k sim-s/GPU-hr}) and aggregate committed bandwidth (\texttt{MiB/s}) under the \emph{Solver-Supported Dynamics Schema}; full correctness, reader, guardrail, and fault-recovery checks appear in Table~\ref{tab:reliability_matrix}.}
  \label{fig:goodput_overview}
\end{figure}

Figure~\ref{fig:forensics} shows (a)~clone-vs-diverse entropy forensics on \texttt{B2-IPC}, (b)~\texttt{B0} schema and persistence scaling, and (c)~matched shard-granularity attribution on \texttt{B3-medium} ($25$ vs.\ $100$ frames/shard). Figure~\ref{fig:goodput_overview} compares 8-GPU durable goodput and committed bandwidth across all four solver families. Tables~\ref{tab:sustained_60s}, \ref{tab:ipc_paired10}, \ref{tab:state_dyn_decomp}, and \ref{tab:reliability_matrix} report full 60\,s sustained telemetry, 10-seed alternating paired IPC statistics, matched granularity attribution, and the complete verification matrix.

\begin{landscape}
\begin{table}[H]
\centering
\caption{Eight-GPU sustained production (60\,s, three paired seeds) and B4 background audits (120\,s, one run per strategy). Wait sums compression-thread waiting time across eight GPUs, with two threads per GPU for B0 and four for B3-med under Decoupled-L4. Offline audits cover all CRC32 records and sample physics every ten frames on B0 and every five on B3-med. Prod+Aud includes serial audit time. Capacity checks run at each control step for rigid bodies (60 and 120\,s) and SAP (120\,s).}
\label{tab:sustained_60s}
\footnotesize
\setlength{\tabcolsep}{2.4pt}
\renewcommand{\arraystretch}{1.02}
\begin{tabular}{lrcrcrcccrc}
\toprule
\begin{tabular}[c]{@{}l@{}}\textbf{Workload \& Mode}\\\textbf{(8 GPUs, 60 s)}\end{tabular} & \begin{tabular}[c]{@{}r@{}}\textbf{Prod $R_2$}\\\textbf{(env-steps/s)}\end{tabular} & \begin{tabular}[c]{@{}c@{}}\textbf{CV /}\\\textbf{cyc/s}\end{tabular} & \begin{tabular}[c]{@{}r@{}}\textbf{sim-s/}\\\textbf{GPU-hr}\end{tabular} & \begin{tabular}[c]{@{}c@{}}\textbf{Aud}\\\textbf{(s)}\end{tabular} & \begin{tabular}[c]{@{}r@{}}\textbf{Prod+Aud}\\\textbf{(env-steps/s)}\end{tabular} & \begin{tabular}[c]{@{}c@{}}\textbf{BW}\\\textbf{(MiB/s / MB/s)}\end{tabular} & \begin{tabular}[c]{@{}c@{}}\textbf{GiB /}\\\textbf{CR}\end{tabular} & \begin{tabular}[c]{@{}c@{}}\textbf{Wait}\\\textbf{(thr-s)}\end{tabular} & \begin{tabular}[c]{@{}r@{}}\textbf{RSS}\\\textbf{(MiB)}\end{tabular} & \begin{tabular}[c]{@{}c@{}}\textbf{Contact Ovf /}\\\textbf{Tier-2}\end{tabular} \\
\midrule
B0 SyncRaw & 240,327.2 $\pm$ 462.5 & 0.19\% & 2,162,945 & 8.0 & 212,149.6 & 465.8 / 488.4 & 27.3 / $1.00\times$ & 0.0 & 17,720 & NONE / PASS (1/10) \\
B0 Dec.-L4 Zstd & 318,194.8 $\pm$ 1,879.2 & 0.59\% & 2,863,754 & 7.9 & 281,166.6 & 134.0 / 140.5 & 7.9 / $4.60\times$ & 0.0 & 16,181 & NONE / PASS (1/10) \\
B3-med SyncRaw & 9,605.8 $\pm$ 250.8 & 2.61\% & 86,453 & 16.1 & 7,581.2 & 900.8 / 944.5 & 53.1 / $1.00\times$ & 0.0 & 12,230 & N/A / PASS (1/5) \\
B3-med Dec.-L4 Zstd & 19,201.3 $\pm$ 89.9 & 0.47\% & 172,812 & 46.8 & 10,905.0 & 1,414.5 / 1,483.2 & 84.6 / $1.27\times$ & 928.5 & 13,088 & N/A / PASS (1/5) \\
\midrule
\textbf{B4 audit (8 GPUs, 120 s)} & \textbf{$R_2$} & \textbf{cyc/s} & \textbf{$G_2$} & \textbf{Tail} & \textbf{Jobs passed} & \textbf{BW} & \textbf{Cycles / CR} & \textbf{Audit/job} & \textbf{RSS} & \textbf{Ovf / Tier-2} \\
\midrule
B4 120 s PropStatic (bg aud) & 14,466.1 & 0.593/s & 130,195 & 0.6 ms tail & 305/305 T2 & 342.7 / 359.4 & 74 cyc / $1.28\times$ & 541 ms/job & -- & NONE / PASS \\
B4 120 s Anti-Thrash (bg aud) & 11,319.6 & 0.467/s & 101,877 & 0.5 ms tail & 242/242 T2 & 260.6 / 273.2 & 59 cyc / $1.29\times$ & 526 ms/job & -- & NONE / PASS \\
\bottomrule
\end{tabular}
\end{table}

\vspace{6pt}
\begin{table}[H]
\centering
\caption{Paired IPC trials (AB/BA order, rates in env-steps/s). $G_1$ compares the device bridge with Native-Corrected. $G_2$ compares bridge plus Decoupled-L4 with Native-Corrected plus SyncRaw. Both one-GPU comparisons use the same ten seeds. The eight-GPU test uses five. We report the mean, SD and 95\% CI of per-seed ratios and two-sided $t$-tests of their log ratios against zero (* denotes $p<0.05$).}
\label{tab:ipc_paired10}
\footnotesize
\setlength{\tabcolsep}{4.0pt}
\renewcommand{\arraystretch}{1.02}
\begin{tabularx}{\linewidth}{l c r r c c c >{\raggedright\arraybackslash}X}
\toprule
\textbf{Benchmark \& Regime} & \textbf{Pairs} & \begin{tabular}[c]{@{}r@{}}\textbf{Baseline}\\\textbf{(CV)}\end{tabular} & \begin{tabular}[c]{@{}r@{}}\textbf{HetOpt}\\\textbf{(CV)}\end{tabular} & \begin{tabular}[c]{@{}c@{}}\textbf{Paired Ratio}\\\textbf{$\pm$ SD}\end{tabular} & \textbf{95\% CI} & \begin{tabular}[c]{@{}c@{}}\textbf{p-value}\\\textbf{(Verdict)}\end{tabular} & \textbf{Diagnosis / Note} \\
\midrule
B2-small 1G Pure G1 & 10 & 981.8 (9.1\%) & 1,106.9 (11.3\%) & $1.132\times$ $\pm$ 0.126 & [1.042, 1.222] & $0.0080^*$ & vel ok ($<10^{-3}$ m/s) \\
B2-small 1G Durable G2 & 10 & 987.3 (11.0\%) & 1,191.4 (5.6\%) & $1.217\times$ $\pm$ 0.113 & [1.136, 1.297] & $0.0001^*$ & 10/10 pos., vel ok \\
B2-medium 1G Pure G1 & 10 & 279.3 (10.7\%) & 266.4 (18.7\%) & $0.952\times$ $\pm$ 0.142 & [0.851, 1.054] & 0.249 (n.s.) & Newton >97\%; vel ok \\
B2-medium 1G Durable G2 & 10 & 272.3 (10.5\%) & 302.0 (11.1\%) & $1.123\times$ $\pm$ 0.185 & [0.990, 1.256] & 0.093 (n.s.) & Newton >97\%; vel ok \\
\midrule
B2-small 8G Durable G2 & 5 & 6,615.3 (10.0\%) & 7,157.8 (15.8\%) & $1.096\times$ $\pm$ 0.225 & [0.817, 1.375] & 0.515 (n.s.) & Straggler $1.13\times$--$1.46\times$ \\
\bottomrule
\end{tabularx}
\end{table}

\end{landscape}
\begin{landscape}
\begin{table}[p]
\centering
\caption{1-GPU and 8-GPU throughput comparing State-Only vs.\ Solver-Supported Dynamics Schema and matched shard-granularity decomposition (25 vs.\ 100 frames/shard, denoted fr/sh) from the dedicated multi-tier/granularity sweep (cross-run variation vs.\ Tables~\ref{tab:master_ablation}--\ref{tab:main_b3_ablation} is within normal seed/run variance: $<0.8\%$ on B3-medium, within $3.5\%$ CV on B2-SAP).}
\label{tab:state_dyn_decomp}
\fontsize{6.9}{7.6}\selectfont
\setlength{\tabcolsep}{2.8pt}
\renewcommand{\arraystretch}{0.78}
\begin{tabular}{llccrrcrccc}
\toprule
\textbf{Grp.} & \textbf{Configuration} & \textbf{GPUs} & \begin{tabular}[c]{@{}c@{}}\textbf{Frames/}\\\textbf{Shard}\end{tabular} & \begin{tabular}[c]{@{}r@{}}\textbf{Frame}\\\textbf{(B)}\end{tabular} & \begin{tabular}[c]{@{}r@{}}\textbf{$R_1/R_2$}\\\textbf{(env-steps/s)}\end{tabular} & \textbf{CV} & \begin{tabular}[c]{@{}r@{}}\textbf{sim-s/}\\\textbf{GPU-hr}\end{tabular} & \begin{tabular}[c]{@{}c@{}}\textbf{BW}\\\textbf{(MiB/s / MB/s)}\end{tabular} & \textbf{CR} & \textbf{Stalls} \\
\midrule
Tier & B0 Rigid (1G, Pure G1) & 1 & 25 & 260,096 & 73,618.8 $\pm$ 4,548.8 & 6.18\% & 5,300,555 & 0.0 / 0.0 & $0.00\times$ & 0.0 \\
Tier & B0 Rigid (8G, Pure G1) & 8 & 25 & 260,096 & 557,790.4 $\pm$ 5,747.5 & 1.03\% & 5,020,114 & 0.0 / 0.0 & $0.00\times$ & 0.0 \\
Tier & B0 Rigid (1G, State-Only, Dec.-L4 Zstd) & 1 & 100 & 58,368 & 64,685.5 $\pm$ 805.3 & 1.24\% & 4,657,353 & 17.6 / 18.4 & $1.60\times$ & 0.0 \\
Tier & B0 Rigid (8G, State-Only, Dec.-L4 Zstd) & 8 & 100 & 58,368 & 505,389.6 $\pm$ 6,087.9 & 1.20\% & 4,548,506 & 136.9 / 143.5 & $1.61\times$ & 0.0 \\
Tier & B0 Rigid (1G, SolverDyn, Dec.-L4 Zstd) & 1 & 100 & 260,096 & 45,990.8 $\pm$ 394.5 & 0.86\% & 3,311,337 & 18.5 / 19.4 & $4.82\times$ & 0.0 \\
Tier & B0 Rigid (8G, SolverDyn, Dec.-L4 Zstd) & 8 & 100 & 260,096 & 350,798.5 $\pm$ 771.2 & 0.22\% & 3,157,186 & 140.7 / 147.5 & $4.83\times$ & 0.0 \\
Tier & B2-SAP (1G, Pure G1) & 1 & 25 & 925,056 & 593.3 $\pm$ 9.9 & 1.66\% & 42,715 & 0.0 / 0.0 & $0.00\times$ & 0.0 \\
Tier & B2-SAP (1G, State-Only, Dec.-L4 Zstd) & 1 & 50 & 353,792 & 580.9 $\pm$ 3.8 & 0.65\% & 41,825 & 5.7 / 6.0 & $1.07\times$ & 0.0 \\
Tier & B2-SAP (1G, SolverDyn, Dec.-L4 Zstd) & 1 & 50 & 925,056 & 568.9 $\pm$ 9.2 & 1.62\% & 40,958 & 7.3 / 7.6 & $2.15\times$ & 0.0 \\
Tier & B2-SAP (8G, SolverDyn, Dec.-L4 Zstd) & 8 & 50 & 925,056 & 4,367.7 $\pm$ 153.2 & 3.51\% & 39,310 & 56.0 / 58.7 & $2.15\times$ & 0.0 \\
Tier & B2-sm IPC (1G, Nat.-Corr. SyncRaw, SolverDyn) & 1 & 100 & 177,920 & 893.8 $\pm$ 138.8 & 15.53\% & 64,351 & 9.5 / 9.9 & $1.00\times$ & 0.0 \\
Tier & B2-sm IPC (1G, State-Only, Dev.Bridge+Dec.-L4) & 1 & 100 & 177,088 & 902.5 $\pm$ 105.7 & 11.71\% & 64,981 & 8.9 / 9.4 & $1.07\times$ & 0.0 \\
Tier & B2-sm IPC (1G, SolverDyn, Dev.Bridge+Dec.-L4) & 1 & 100 & 177,920 & 1,004.8 $\pm$ 91.2 & 9.08\% & 72,345 & 10.0 / 10.5 & $1.07\times$ & 0.0 \\
Tier & B2-sm IPC (8G, SolverDyn, Dev.Bridge+Dec.-L4) & 8 & 100 & 177,920 & 8,160.1 $\pm$ 2,162.1 & 26.50\% & 73,441 & 81.2 / 85.2 & $1.07\times$ & 0.0 \\
Tier & B2-med IPC (1G, Nat.-Corr. SyncRaw, SolverDyn) & 1 & 100 & 186,752 & 269.8 $\pm$ 11.4 & 4.23\% & 19,426 & 12.0 / 12.6 & $1.00\times$ & 0.0 \\
Tier & B2-med IPC (1G, SolverDyn, Dev.Bridge+Dec.-L4) & 1 & 100 & 186,752 & 306.6 $\pm$ 41.0 & 13.36\% & 22,077 & 12.8 / 13.4 & $1.07\times$ & 0.0 \\
Tier & B3-med PBD (1G, Pure G1) & 1 & 25 & 6,292,992 & 3,164.0 $\pm$ 8.6 & 0.27\% & 227,811 & 0.0 / 0.0 & $0.00\times$ & 0.0 \\
Tier & B3-med PBD (1G, State-Only, Dec.-L4 Zstd) & 1 & 25 & 6,292,992 & 2,995.1 $\pm$ 7.4 & 0.25\% & 215,647 & 247.9 / 259.9 & $1.13\times$ & 0.0 \\
Tier & B3-med PBD (1G, SolverDyn, Dec.-L4 Zstd) & 1 & 25 & 6,292,992 & 3,001.6 $\pm$ 4.9 & 0.16\% & 216,114 & 248.4 / 260.5 & $1.13\times$ & 0.0 \\
Tier & B3-med PBD (8G, SolverDyn, Dec.-L4 Zstd) & 8 & 25 & 6,292,992 & 16,285.8 $\pm$ 51.5 & 0.32\% & 146,572 & 1,346.5 / 1,411.9 & $1.13\times$ & 66.7 \\
\midrule
Decomp & B0 Rigid (1G, SyncRaw, 25 fr/sh) & 1 & 25 & 260,096 & 31,668.3 $\pm$ 10,248.0 & 32.36\% & 2,280,119 & 61.4 / 64.4 & $1.00\times$ & 0.0 \\
Decomp & B0 Rigid (1G, Dec.-L4 Raw, 25 fr/sh) & 1 & 25 & 260,096 & 45,748.5 $\pm$ 1,016.1 & 2.22\% & 3,293,891 & 88.7 / 93.0 & $1.00\times$ & 0.0 \\
Decomp & B0 Rigid (1G, Dec.-L4 Zstd, 25 fr/sh) & 1 & 25 & 260,096 & 46,425.1 $\pm$ 1,012.3 & 2.18\% & 3,342,610 & 18.7 / 19.6 & $4.82\times$ & 0.0 \\
Decomp & B0 Rigid (1G, SyncRaw, 100 fr/sh) & 1 & 100 & 260,096 & 31,742.7 $\pm$ 10,235.9 & 32.25\% & 2,285,477 & 61.5 / 64.5 & $1.00\times$ & 0.0 \\
Decomp & B0 Rigid (1G, Dec.-L4 Raw, 100 fr/sh) & 1 & 100 & 260,096 & 43,405.9 $\pm$ 1,379.2 & 3.18\% & 3,125,223 & 84.1 / 88.2 & $1.00\times$ & 0.0 \\
Decomp & B0 Rigid (8G, SyncRaw, 100 fr/sh) & 8 & 100 & 260,096 & 186,759.0 $\pm$ 82,144.1 & 43.98\% & 1,680,831 & 362.0 / 379.6 & $1.00\times$ & 0.0 \\
Decomp & B0 Rigid (8G, Dec.-L4 Raw, 100 fr/sh) & 8 & 100 & 260,096 & 271,539.9 $\pm$ 1,114.8 & 0.41\% & 2,443,859 & 526.3 / 551.9 & $1.00\times$ & 0.0 \\
Decomp & B3-med PBD (1G, SyncRaw, 25 fr/sh) & 1 & 25 & 6,292,992 & 1,998.9 $\pm$ 62.2 & 3.11\% & 143,922 & 187.4 / 196.6 & $1.00\times$ & 0.0 \\
Decomp & B3-med PBD (1G, Dec.-L4 Raw, 25 fr/sh) & 1 & 25 & 6,292,992 & 3,014.3 $\pm$ 12.3 & 0.41\% & 217,026 & 282.7 / 296.4 & $1.00\times$ & 0.0 \\
Decomp & B3-med PBD (1G, SyncRaw, 100 fr/sh) & 1 & 100 & 6,292,992 & 1,984.6 $\pm$ 114.4 & 5.77\% & 142,892 & 186.1 / 195.1 & $1.00\times$ & 0.0 \\
Decomp & B3-med PBD (1G, Dec.-L4 Raw, 100 fr/sh) & 1 & 100 & 6,292,992 & 2,716.3 $\pm$ 13.3 & 0.49\% & 195,570 & 254.7 / 267.1 & $1.00\times$ & 0.0 \\
Decomp & B3-med PBD (1G, Dec.-L4 Zstd, 100 fr/sh) & 1 & 100 & 6,292,992 & 2,722.7 $\pm$ 20.1 & 0.74\% & 196,032 & 225.2 / 236.2 & $1.13\times$ & 0.0 \\
Decomp & B3-med PBD (8G, SyncRaw, 25 fr/sh) & 8 & 25 & 6,292,992 & 9,500.4 $\pm$ 222.4 & 2.34\% & 85,504 & 890.9 / 934.2 & $1.00\times$ & 0.0 \\
Decomp & B3-med PBD (8G, Dec.-L4 Raw, 25 fr/sh) & 8 & 25 & 6,292,992 & 13,751.6 $\pm$ 62.8 & 0.46\% & 123,764 & 1,289.5 / 1,352.2 & $1.00\times$ & 123.0 \\
Decomp & B3-med PBD (8G, SyncRaw, 100 fr/sh) & 8 & 100 & 6,292,992 & 9,487.8 $\pm$ 236.9 & 2.50\% & 85,390 & 889.7 / 932.9 & $1.00\times$ & 0.0 \\
Decomp & B3-med PBD (8G, Dec.-L4 Raw, 100 fr/sh) & 8 & 100 & 6,292,992 & 11,354.9 $\pm$ 28.3 & 0.25\% & 102,194 & 1,064.8 / 1,116.5 & $1.00\times$ & 0.0 \\
Decomp & B3-med PBD (8G, Dec.-L4 Zstd, 100 fr/sh) & 8 & 100 & 6,292,992 & 12,015.3 $\pm$ 56.9 & 0.47\% & 108,138 & 993.5 / 1,041.7 & $1.13\times$ & 0.0 \\
\bottomrule
\end{tabular}
\end{table}
\end{landscape}

\begin{table}[htbp]
\centering
\caption{End-to-end verification matrix covering simulator-free readers, PBD runtime fallback guardrails, fault-injection recovery tests, valid-only G2 numerator accounting, and decoupled Tier-2 offline audits.}
\label{tab:reliability_matrix}
\fontsize{7.5}{8.8}\selectfont
\setlength{\tabcolsep}{3.0pt}
\begin{tabularx}{\linewidth}{l l c >{\raggedright\arraybackslash}X}
\toprule
\textbf{Category} & \textbf{Verification Test} & \textbf{Outcome} & \textbf{Measured Verification Evidence} \\
\midrule
Standalone Reader & Simulator-free decode: B0 (Rigid) & PASS & 0 simulator/PyTorch imports; 100 frames, 11 ch; unsupported: none (within schema) \\
Standalone Reader & Simulator-free decode: B2-SAP & PASS & 0 simulator/PyTorch imports; 100 frames, 8 ch; unsupported: none (within schema) \\
Standalone Reader & Simulator-free decode: B2-IPC & PASS & 0 simulator/PyTorch imports; 100 frames, 7 ch; unsupported: none (within schema) \\
Standalone Reader & Simulator-free decode: B3-PBD & PASS & 0 simulator/PyTorch imports; 100 frames, 2 ch; unsupported: contact impulse (omitted) \\
\midrule
PBD Safety Guard & Odd stretch iterations ($k{=}3$) & PASS & Automatic fallback $\to$ native kernel (odd iteration count) \\
PBD Safety Guard & Runtime material mutation & PASS & Automatic fallback $\to$ native kernel (runtime stiffness change) \\
PBD Safety Guard & Unsupported fp64 precision & PASS & Automatic fallback $\to$ native kernel (non-fp32 precision) \\
\midrule
Fault Recovery & SIGKILL mid-data write & PASS & Exit -9; 10 pre, 1 quarantined, 12/12 resumed, 0 duplicates \\
Fault Recovery & SIGKILL mid-index write & PASS & Exit -9; 10 pre, 2 quarantined, 12/12 resumed, 0 duplicates \\
Fault Recovery & SIGKILL post-commit replace & PASS & Exit -9; 11 pre, 0 quarantined, 12/12 resumed, 0 duplicates \\
Fault Recovery & Disk full (ENOSPC) & PASS & 0 deadlock (0.203 s); 5 pre, 15 resumed, 0 duplicates, 0 corrupt \\
Fault Recovery & Compressor thread exception & PASS & 0 deadlock (0.129 s); 5 pre, 15 resumed, 0 duplicates, 0 corrupt \\
Fault Recovery & Writer thread exception & PASS & 0 deadlock (0.158 s); 5 pre, 15 resumed, 0 duplicates, 0 corrupt \\
Fault Recovery & Hung worker isolation \& respawn & PASS & Detected in 2.002 s; stale worker reaped, respawn retry passed \\
\midrule
G2 Accounting & Valid-only numerator filtering & PASS & Invalid job dropped from numerator (0 steps), 6.0 GPU-s retained in denominator; retry deduplicated \\
\midrule
60 s Sustained Audit & B0 60 s Dec.-L4 Zstd & PASS & 24/24 rank-runs PASS, 447,555 CRC records (100\% CRC + 1/10 phys., 0 contact ovf), audit 7.9 s, RSS 16,181 MiB \\
60 s Sustained Audit & B3-med 60 s Dec.-L4 Zstd & PASS & 24/24 rank-runs PASS, 55,107 CRC records (100\% CRC + 1/5 phys. (ovf N/A on PBD)), audit 46.8 s, RSS 13,088 MiB \\
\midrule
B4 Per-Job Tier-2 & Proportional Static (120 s) & PASS & 305/305 batch jobs PASS (100\%), 541 ms/job, tail wait 0.6 ms \\
B4 Per-Job Tier-2 & Anti-Thrash Affinity (120 s) & PASS & 242/242 batch jobs PASS (100\%), 526 ms/job, tail wait 0.5 ms \\
\bottomrule
\end{tabularx}
\end{table}

%===============================================================================
\clearpage
\section{Complete Multi-GPU Fleet Scheduling Breakdown}
\label{app:sched}

\begin{figure}[H]
  \centering
  \includegraphics[width=\textwidth]{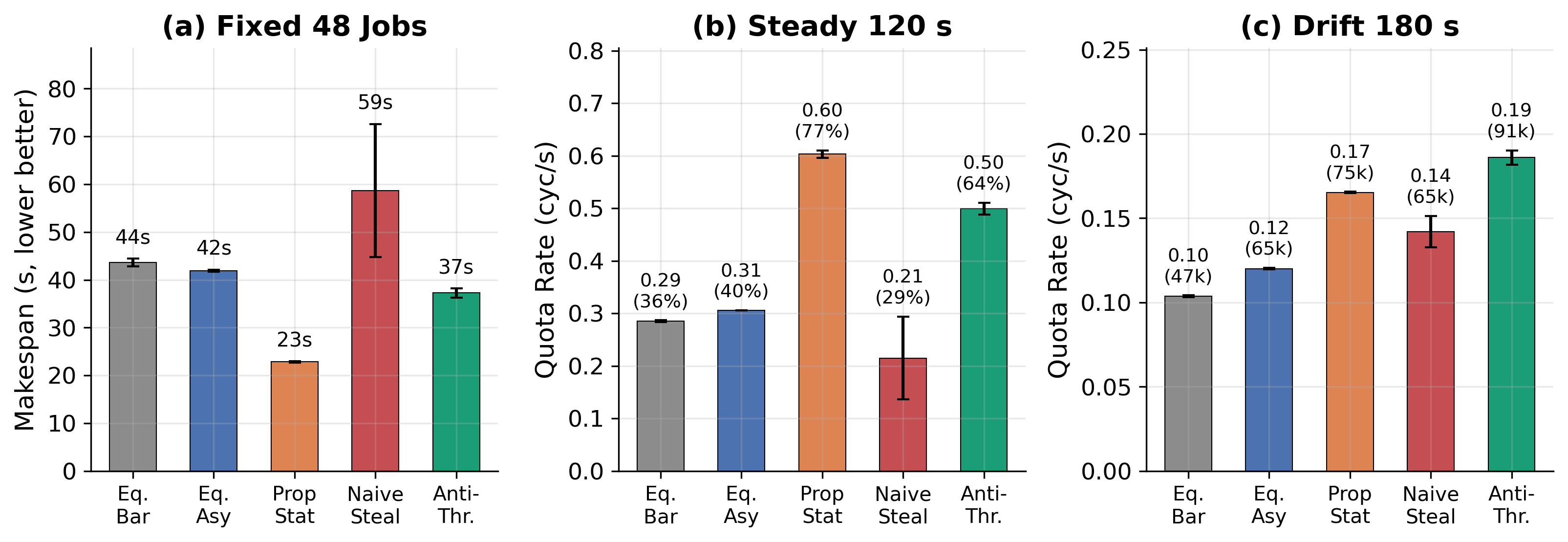}
  \caption{\textbf{Full 5-strategy 8-GPU scheduling comparison ($3$ repeats, pre-generated queues).} (a)~Fixed-48 batch-job makespan wall time. (b)~Steady 120\,s quota cycle rate and Worker Productive-Time Fraction. (c)~Drifting 180\,s weighted quota cycle rate and aggregate $G_2$ (\texttt{k sim-s/GPU-hr}).}
  \label{fig:b4_5strat}
\end{figure}

Figure~\ref{fig:b4_5strat} and Tables~\ref{tab:b4_per_family}, \ref{tab:b4_5strategy}, and \ref{tab:sched_strong_300s} report the complete 5-strategy comparison across Fixed-48, Steady-120\,s, and Drifting-180\,s workloads, per-family valid batch jobs and simulation seconds, and the strong-baseline 180\,s drifting and 300\,s steady amortization study.

\begin{table}[H]
\centering
\caption{Per-family breakdown of valid completed batch jobs (each batch job runs parallel environment episodes: B0 128, B2-SAP 32, B2-IPC 16, B3-PBD 64) and valid physical simulation time (sim-s) across all five scheduling strategies.}
\label{tab:b4_per_family}
\fontsize{7.4}{8.6}\selectfont
\setlength{\tabcolsep}{2.5pt}
\begin{tabular}{llrrrrr}
\toprule
\textbf{Scenario} & \textbf{Strategy} & \begin{tabular}[c]{@{}r@{}}\textbf{B0 Jobs}\\\textbf{(sim-s)}\end{tabular} & \begin{tabular}[c]{@{}r@{}}\textbf{B2-SAP Jobs}\\\textbf{(sim-s)}\end{tabular} & \begin{tabular}[c]{@{}r@{}}\textbf{B2-IPC Jobs}\\\textbf{(sim-s)}\end{tabular} & \begin{tabular}[c]{@{}r@{}}\textbf{B3-PBD Jobs}\\\textbf{(sim-s)}\end{tabular} & \begin{tabular}[c]{@{}r@{}}\textbf{Total}\\\textbf{sim-s}\end{tabular} \\
\midrule
A1: Fixed-48 & Equal Static + Barrier & 12.0 (2,880 s) & 12.0 (797 s) & 12.0 (379 s) & 12.0 (1,446 s) & 5,502 s \\
A1: Fixed-48 & Equal Static + Async & 12.0 (2,880 s) & 12.0 (797 s) & 12.0 (379 s) & 12.0 (1,446 s) & 5,502 s \\
A1: Fixed-48 & Proportional Static & 12.0 (2,880 s) & 12.0 (797 s) & 12.0 (379 s) & 12.0 (1,446 s) & 5,502 s \\
A1: Fixed-48 & Naive Work-Stealing & 12.0 (2,880 s) & 12.0 (797 s) & 12.0 (379 s) & 12.0 (1,446 s) & 5,502 s \\
A1: Fixed-48 & Anti-Thrash Affinity & 12.0 (2,880 s) & 12.0 (797 s) & 12.0 (379 s) & 12.0 (1,446 s) & 5,502 s \\
\midrule
A2: Steady 120 s & Equal Static + Barrier & 36.0 (9,024 s) & 36.0 (2,314 s) & 36.0 (1,123 s) & 36.0 (4,531 s) & 16,992 s \\
A2: Steady 120 s & Equal Static + Async & 40.7 (10,189 s) & 37.7 (2,394 s) & 40.7 (1,280 s) & 40.7 (5,116 s) & 18,978 s \\
A2: Steady 120 s & Proportional Static & 79.3 (19,989 s) & 76.7 (4,871 s) & 78.7 (2,484 s) & 79.0 (9,920 s) & 37,265 s \\
A2: Steady 120 s & Naive Work-Stealing & 31.7 (7,923 s) & 32.7 (2,087 s) & 33.0 (1,046 s) & 33.3 (4,130 s) & 15,187 s \\
A2: Steady 120 s & Anti-Thrash Affinity & 65.3 (16,410 s) & 63.3 (4,013 s) & 65.3 (2,054 s) & 62.3 (7,793 s) & 30,269 s \\
\midrule
B: Drift 180 s & Equal Static + Barrier & 19.0 (4,826 s) & 33.0 (2,102 s) & 79.0 (2,499 s) & 79.0 (9,920 s) & 19,347 s \\
B: Drift 180 s & Equal Static + Async & 30.0 (7,565 s) & 43.3 (2,752 s) & 117.0 (3,677 s) & 98.0 (12,301 s) & 26,294 s \\
B: Drift 180 s & Proportional Static & 37.0 (9,254 s) & 68.0 (4,298 s) & 99.0 (3,130 s) & 107.3 (13,485 s) & 30,166 s \\
B: Drift 180 s & Naive Work-Stealing & 32.0 (8,038 s) & 57.7 (3,641 s) & 109.3 (3,445 s) & 99.7 (12,529 s) & 27,653 s \\
B: Drift 180 s & Anti-Thrash Affinity & 41.0 (10,257 s) & 67.0 (4,254 s) & 141.7 (4,460 s) & 144.0 (18,112 s) & 37,083 s \\
\bottomrule
\end{tabular}
\end{table}

\begin{landscape}
\begin{table}[H]
\centering
\caption{Five-strategy 8-GPU multi-solver sweep with pre-generated per-family queues, independent IPC resets, Solver-Supported Dynamics Schema persistence, and Worker Productive-Time Fraction. Cross-sweep $G_2$ for shared 180\,s drift strategies matches Tables~\ref{tab:main_sched} and~\ref{tab:sched_strong_300s} within $2.5\%$ (Anti-Thrash: $91.3\text{k}$ vs.\ $89.1\text{k}$\,sim-s/GPU-hr).}
\label{tab:b4_5strategy}
\fontsize{7.3}{8.3}\selectfont
\setlength{\tabcolsep}{3.2pt}
\renewcommand{\arraystretch}{0.88}
\begin{tabular}{llcccrcccc}
\toprule
\textbf{Scenario} & \textbf{Strategy} & \begin{tabular}[c]{@{}c@{}}\textbf{Wall}\\\textbf{(s)}\end{tabular} & \begin{tabular}[c]{@{}c@{}}\textbf{Quota}\\\textbf{Cycles}\end{tabular} & \textbf{Cycles/s} & \begin{tabular}[c]{@{}r@{}}\textbf{G2}\\\textbf{(sim-s/GPU-hr)}\end{tabular} & \begin{tabular}[c]{@{}c@{}}\textbf{Prod}\\\textbf{\%}\end{tabular} & \begin{tabular}[c]{@{}c@{}}\textbf{BW}\\\textbf{(MiB/s / MB/s)}\end{tabular} & \begin{tabular}[c]{@{}c@{}}\textbf{Steals /}\\\textbf{Sw (GPU-s)}\end{tabular} & \textbf{Valid} \\
\midrule
A1: Fixed-48 & Equal Static + Barrier & 43.64 $\pm$ 0.83 & 12.0 & 0.2750 $\pm$ 0.0052 & 56,754 $\pm$ 1,083 & 36.2\% & 148.2 / 155.4 & 0.0 / 0.0 s & PASS \\
A1: Fixed-48 & Equal Static + Async & 41.89 $\pm$ 0.21 & 12.0 & 0.2865 $\pm$ 0.0015 & 59,107 $\pm$ 300 & 36.5\% & 154.3 / 161.8 & 0.0 / 0.0 s & PASS \\
A1: Fixed-48 & Proportional Static + Async & 22.83 $\pm$ 0.14 & 12.0 & 0.5255 $\pm$ 0.0031 & 108,440 $\pm$ 649 & 68.0\% & 283.2 / 297.0 & 0.0 / 0.0 s & PASS \\
A1: Fixed-48 & Naive Work-Stealing & 58.68 $\pm$ 13.91 & 12.0 & 0.2115 $\pm$ 0.0446 & 43,650 $\pm$ 9,202 & 27.6\% & 114.0 / 119.5 & 6.0 / 209.0 s & PASS \\
A1: Fixed-48 & Anti-Thrash Affinity & 37.25 $\pm$ 0.96 & 12.0 & 0.3223 $\pm$ 0.0082 & 66,501 $\pm$ 1,696 & 42.2\% & 173.6 / 182.1 & 2.0 / 54.8 s & PASS \\
\midrule
A2: Steady 120 s & Equal Static + Barrier & 126.31 $\pm$ 0.71 & 36.0 & 0.2850 $\pm$ 0.0016 & 60,537 $\pm$ 343 & 36.3\% & 159.3 / 167.0 & 0.0 / 0.0 s & PASS \\
A2: Steady 120 s & Equal Static + Async & 123.36 $\pm$ 1.87 & 37.7 & 0.3053 $\pm$ 0.0001 & 69,234 $\pm$ 359 & 39.7\% & 183.1 / 192.0 & 0.0 / 0.0 s & PASS \\
A2: Steady 120 s & Proportional Static + Async & 127.16 $\pm$ 0.58 & 76.7 & 0.6030 $\pm$ 0.0073 & 131,886 $\pm$ 1,927 & 76.9\% & 345.6 / 362.4 & 0.0 / 0.0 s & PASS \\
A2: Steady 120 s & Naive Work-Stealing & 150.94 $\pm$ 17.23 & 31.7 & 0.2150 $\pm$ 0.0789 & 46,375 $\pm$ 16,898 & 29.3\% & 124.3 / 130.3 & 32.0 / 667.5 s & PASS \\
A2: Steady 120 s & Anti-Thrash Affinity & 124.82 $\pm$ 0.76 & 62.3 & 0.4994 $\pm$ 0.0113 & 109,129 $\pm$ 1,928 & 64.5\% & 278.0 / 291.5 & 8.0 / 173.4 s & PASS \\
\midrule
B: Drift 180 s & Equal Static + Barrier & 183.38 $\pm$ 1.05 & 19.0 & 0.1036 $\pm$ 0.0006 & 47,478 $\pm$ 272 & 32.4\% & 228.9 / 240.0 & 0.0 / 0.0 s & PASS \\
B: Drift 180 s & Equal Static + Async & 183.29 $\pm$ 0.66 & 22.0 & 0.1200 $\pm$ 0.0004 & 64,558 $\pm$ 156 & 43.1\% & 286.1 / 300.0 & 0.0 / 0.0 s & PASS \\
B: Drift 180 s & Proportional Static + Async & 181.53 $\pm$ 0.45 & 30.0 & 0.1653 $\pm$ 0.0004 & 74,779 $\pm$ 67 & 54.2\% & 318.6 / 334.0 & 0.0 / 0.0 s & PASS \\
B: Drift 180 s & Naive Work-Stealing & 192.42 $\pm$ 2.13 & 27.3 & 0.1420 $\pm$ 0.0094 & 64,645 $\pm$ 4,367 & 47.8\% & 279.4 / 292.9 & 42.7 / 683.3 s & PASS \\
B: Drift 180 s & Anti-Thrash Affinity & 182.76 $\pm$ 2.27 & 34.0 & 0.1860 $\pm$ 0.0043 & 91,308 $\pm$ 2,102 & 63.2\% & 420.5 / 440.9 & 9.3 / 165.1 s & PASS \\
\bottomrule
\end{tabular}
\end{table}

\vspace{4pt}
\begin{table}[H]
\centering
\caption{Comparison of Anti-Thrash Affinity (starting from equal 2:2:2:2 GPU split with no offline solver-cost prior) against Proportional Static (1:4:1:2), Offline-Calibrated Best Fixed (1:3:2:2), and a Phase-Aware Oracle Reference paying real solver/scene reconstruction costs (35.7 GPU-s) over 180 s drifting and 300 s steady production. Valid Batch Jobs lists per-family completed batch jobs (B0 128, SAP 32, IPC 16, PBD 64 parallel episodes per job).}
\label{tab:sched_strong_300s}
\fontsize{7.3}{8.3}\selectfont
\setlength{\tabcolsep}{2.8pt}
\renewcommand{\arraystretch}{0.88}
\begin{tabular}{llccrccc}
\toprule
\textbf{Scenario} & \textbf{Strategy (GPU Split)} & \begin{tabular}[c]{@{}c@{}}\textbf{Quota Cycles}\\\textbf{(P1+P2)}\end{tabular} & \begin{tabular}[c]{@{}c@{}}\textbf{Cycles/s}\\\textbf{(CV)}\end{tabular} & \begin{tabular}[c]{@{}r@{}}\textbf{G2}\\\textbf{(sim-s/GPU-hr)}\end{tabular} & \begin{tabular}[c]{@{}c@{}}\textbf{Prod}\\\textbf{\%}\end{tabular} & \begin{tabular}[c]{@{}c@{}}\textbf{Steals /}\\\textbf{Sw (GPU-s)}\end{tabular} & \begin{tabular}[c]{@{}c@{}}\textbf{Valid Batch Jobs}\\\textbf{(B0/SAP/IPC/PBD)}\end{tabular} \\
\midrule
Drift 180 s (1:3:1:1$\to$1:1:6:6) & Offline-Calib. Best Fixed (1:3:2:2) & 26.0 (12.0+14.0) & 0.1409 (0.37\%) & 70,200 $\pm$ 163 & 49.6\% & 0.0 / 0.0 s & 34/56/121/103 \\
Drift 180 s (1:3:1:1$\to$1:1:6:6) & Proportional Static (1:4:1:2) & 30.0 (17.0+13.0) & 0.1657 (0.22\%) & 74,879 $\pm$ 165 & 54.4\% & 0.0 / 0.0 s & 37/68/99/107 \\
Drift 180 s (1:3:1:1$\to$1:1:6:6) & Anti-Thrash Affinity (equal-start 2:2:2:2) & 33.7 (16.0+17.7) & 0.1832 (1.07\%) & 89,129 $\pm$ 2,219 & 62.0\% & 12.3 / 193.6 s & 41/67/139/140 \\
Drift 180 s (1:3:1:1$\to$1:1:6:6) & Phase-Aware Oracle Ref (1:5:1:1$\to$1:2:2:3) & 40.0 (21.0+19.0) & 0.2158 (0.32\%) & 97,737 $\pm$ 526 & 71.9\% & 3.0 / 35.7 s & 48/87/158/140 \\
\midrule
Steady 300 s (1:1:1:1) & Offline-Calib. Best Fixed (1:3:2:2) & 140.3 & 0.4588 (0.10\%) & 99,125 $\pm$ 137 & 58.3\% & 0.0 / 0.0 s & 143/140/143/143 \\
Steady 300 s (1:1:1:1) & Anti-Thrash Affinity (equal-start 2:2:2:2) & 163.0 & 0.5323 (1.70\%) & 114,801 $\pm$ 2,210 & 67.9\% & 17.7 / 357.0 s & 166/163/166/165 \\
Steady 300 s (1:1:1:1) & Proportional Static (1:4:1:2) & 187.7 & 0.6166 (0.51\%) & 132,899 $\pm$ 568 & 77.8\% & 0.0 / 0.0 s & 191/188/190/191 \\
\bottomrule
\end{tabular}
\end{table}

\end{landscape}

%===============================================================================
\section{Extended Codec Trade-Off Audit and Reproducibility Notes}
\label{app:codecs}

\begin{figure}[H]
  \centering
  \includegraphics[width=\textwidth]{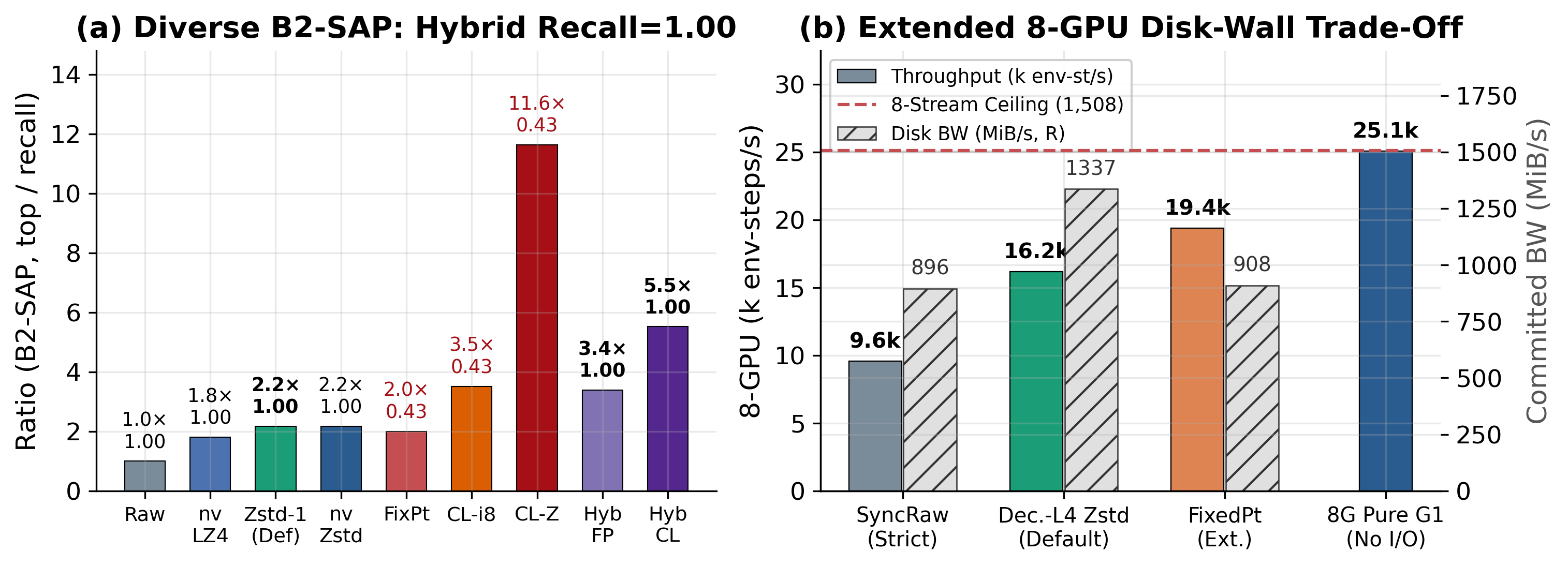}
  \caption{\textbf{Diverse-trajectory codec trade-offs.} (a)~On randomized \texttt{B2-SAP} ($647{,}986$ real contact impulses), pure lossy codecs drop contact \texttt{support\_recall} to $0.43$, whereas hybrid lossy-kinematics / lossless-contact backends restore exact recall ($1.00$) at $3.39\times$--$5.52\times$. (b)~Extended 8-GPU \texttt{B3-medium} trade-off: under an abs/RMSE-only policy, \texttt{gpu\_fixedpoint} reaches $19.4\text{k}$\,env-steps/s ($77.3\%$ of 8-GPU $R_1$, $+19.9\%$ over lossless Zstd-1) at $908$\,MiB/s.}
  \label{fig:codecs}
\end{figure}

Figure~\ref{fig:codecs} and Table~\ref{tab:diverse_codecs} present the full 9-codec audit on randomized \texttt{B3-medium} and \texttt{B2-small SAP} ($647{,}986$ non-zero impulses), distinguishing absolute/RMSE plus exact-contact bounds from strict near-zero relative velocity bounds, alongside the extended 8-GPU \texttt{gpu\_fixedpoint} disk-wall test (\texttt{CodecEngine + AsyncWriter}).

\paragraph{Reproducibility Checklist.}
All experiments ran on pinned upstream commits (Genesis \texttt{18b7711d}, quadrants \texttt{b6f6cff0}, libuipc \texttt{788cbecd}) with CUDA 12.4 and NVIDIA Driver 550.144.03 on an 8$\times$ A800-SXM4-80GB node. Benchmark tables are generated from frozen JSON logs and validated by automated consistency checks (binary-to-decimal ratio $1.048576$, paired Student-$t$ degrees of freedom, scaling efficiencies, and validity invariants).

\paragraph{Code and Data Availability.}
The HetOpt source code, Genesis patch, schema specifications, benchmark configurations, reproduction scripts, and experimental result summaries are available at \url{https://github.com/hesd10/HetOpt}.

\begin{landscape}
\begin{table}[p]
\centering
\caption{Per-channel error audit on randomized B3-medium (contact impulse unsupported on PBD, marked N/A) and B2-small SAP (647,986 non-zero impulses), distinguishing abs/RMSE plus exact-contact bounds from strict near-zero relative error bounds. Bottom row: extended 8-GPU \texttt{gpu\_fixedpoint} test ($19{,}373.2 \pm 76.97$\,env-steps/s [st/s], CV $0.40\%$, $77.3\%$ of 8-GPU $R_1$, $+19.9\%$ vs.\ lossless Zstd at $908.4$\,MiB/s / $952.5$\,MB/s).}
\label{tab:diverse_codecs}
\fontsize{7.5}{8.8}\selectfont
\setlength{\tabcolsep}{3.0pt}
\begin{tabular}{llcrcccccc}
\toprule
\textbf{Scene} & \textbf{Codec Backend} & \textbf{CR} & \begin{tabular}[c]{@{}r@{}}\textbf{Encode Rate /}\\\textbf{8G BW}\end{tabular} & \begin{tabular}[c]{@{}c@{}}\textbf{Pos. Error}\\\textbf{(abs / rel)}\end{tabular} & \begin{tabular}[c]{@{}c@{}}\textbf{Vel. Error}\\\textbf{(abs / rel)}\end{tabular} & \begin{tabular}[c]{@{}c@{}}\textbf{Imp. Error /}\\\textbf{Recall}\end{tabular} & \begin{tabular}[c]{@{}c@{}}\textbf{Zero}\\\textbf{Exact}\end{tabular} & \begin{tabular}[c]{@{}c@{}}\textbf{Abs/RMSE}\\\textbf{+ Imp.}\end{tabular} & \begin{tabular}[c]{@{}c@{}}\textbf{Strict}\\\textbf{Contract}\end{tabular} \\
\midrule
B3-med (Diverse) & Raw (fp32) & $1.00\times$ & 1,506.5 MiB/s & $0.0$ / $0.0$ & $0.0$ / $0.0$ & N/A & N/A & PASS & PASS \\
B3-med (Diverse) & Zstd-1 (Default) & $1.10\times$ & 441.6 MiB/s & $0.0$ / $0.0$ & $0.0$ / $0.0$ & N/A & N/A & PASS & PASS \\
B3-med (Diverse) & nvCOMP LZ4 & $1.02\times$ & 415.0 MiB/s & $0.0$ / $0.0$ & $0.0$ / $0.0$ & N/A & N/A & PASS & PASS \\
B3-med (Diverse) & nvCOMP Zstd & $1.13\times$ & 603.0 MiB/s & $0.0$ / $0.0$ & $0.0$ / $0.0$ & N/A & N/A & PASS & PASS \\
B3-med (Diverse) & GPU Fixed-Point (int16) & $2.00\times$ & 1,833.5 MiB/s & $10^{-5}$ / $2.0\times 10^{-4}$ & $10^{-4}$ / $10^{-1}$ & N/A & N/A & PASS & FAIL \\
B3-med (Diverse) & GPU Closed-Loop Int8 & $1.16\times$ & 1,184.4 MiB/s & $10^{-5}$ / $2.0\times 10^{-4}$ & $10^{-4}$ / $10^{-1}$ & N/A & N/A & PASS & FAIL \\
B3-med (Diverse) & GPU Closed-Loop + Zstd & $1.51\times$ & 348.1 MiB/s & $10^{-5}$ / $2.0\times 10^{-4}$ & $10^{-4}$ / $10^{-1}$ & N/A & N/A & PASS & FAIL \\
B3-med (Diverse) & Hybrid FixedPt + Lossless Imp. & $2.00\times$ & 2,341.6 MiB/s & $10^{-5}$ / $2.0\times 10^{-4}$ & $10^{-4}$ / $10^{-1}$ & N/A & N/A & PASS & FAIL \\
B3-med (Diverse) & Hybrid ClosedLoop + Lossless Imp. & $1.51\times$ & 365.0 MiB/s & $10^{-5}$ / $2.0\times 10^{-4}$ & $10^{-4}$ / $10^{-1}$ & N/A & N/A & PASS & FAIL \\
\midrule
B2-SAP (648k imp) & Raw (fp32) & $1.00\times$ & 240.2 MiB/s & $0.0$ / $0.0$ & $0.0$ / $0.0$ & $0.0$ / 1.0000 & YES & PASS & PASS \\
B2-SAP (648k imp) & Zstd-1 (Default) & $2.17\times$ & 354.4 MiB/s & $0.0$ / $0.0$ & $0.0$ / $0.0$ & $0.0$ / 1.0000 & YES & PASS & PASS \\
B2-SAP (648k imp) & nvCOMP LZ4 & $1.81\times$ & 56.1 MiB/s & $0.0$ / $0.0$ & $0.0$ / $0.0$ & $0.0$ / 1.0000 & YES & PASS & PASS \\
B2-SAP (648k imp) & nvCOMP Zstd & $2.17\times$ & 33.5 MiB/s & $0.0$ / $0.0$ & $0.0$ / $0.0$ & $0.0$ / 1.0000 & YES & PASS & PASS \\
B2-SAP (648k imp) & GPU Fixed-Point (int16) & $2.00\times$ & 424.8 MiB/s & $10^{-5}$ / $2.0\times 10^{-4}$ & $10^{-4}$ / $10^{-1}$ & $2.5\times 10^{-4}$ / 0.4339 & YES & FAIL & FAIL \\
B2-SAP (648k imp) & GPU Closed-Loop Int8 & $3.51\times$ & 494.9 MiB/s & $10^{-5}$ / $2.0\times 10^{-4}$ & $10^{-4}$ / $10^{-1}$ & $2.5\times 10^{-4}$ / 0.4339 & YES & FAIL & FAIL \\
B2-SAP (648k imp) & GPU Closed-Loop + Zstd & $11.63\times$ & 377.7 MiB/s & $10^{-5}$ / $2.0\times 10^{-4}$ & $10^{-4}$ / $10^{-1}$ & $2.5\times 10^{-4}$ / 0.4339 & YES & FAIL & FAIL \\
B2-SAP (648k imp) & Hybrid FixedPt + Lossless Imp. & $3.39\times$ & 381.5 MiB/s & $10^{-5}$ / $2.0\times 10^{-4}$ & $10^{-4}$ / $10^{-1}$ & $0.0$ / 1.0000 & YES & PASS & FAIL \\
B2-SAP (648k imp) & Hybrid ClosedLoop + Lossless Imp. & $5.52\times$ & 314.9 MiB/s & $10^{-5}$ / $2.0\times 10^{-4}$ & $10^{-4}$ / $10^{-1}$ & $0.0$ / 1.0000 & YES & PASS & FAIL \\
\midrule
B3-med 8G Ext. & GPU FixedPt (CodecEng+Writer) & $2.00\times$ & 908.4 MiB/s & 19,373.2 $\pm$ 76.97 st/s & CV 0.40\% (77.3\% G1) & +19.9\% vs Zstd & N/A & PASS (1G scr.) & FAIL (vel rel) \\
\bottomrule
\end{tabular}
\end{table}
\end{landscape}

\end{document}